\documentclass[apj]{emulateapj}
\usepackage{graphics}
\usepackage{graphicx}
\usepackage{subfigure}
\usepackage[caption=false]{subfig}
\usepackage{epsfig}
\usepackage{alltt}
\usepackage{verbatim}
\usepackage{amsmath}

\usepackage[usenames,dvipsnames]{xcolor}
\definecolor{royalblue}{HTML}{4169E1}
\definecolor{green}{HTML}{008000}

\def\spose#1{\hbox to 0pt{#1\hss}}
\def\simlt{\mathrel{\spose{\lower 3pt\hbox{$\mathchar"218$}}
    \raise 2.0pt\hbox{$\mathchar"13C$}}}
\def\simgt{\mathrel{\spose{\lower 3pt\hbox{$\mathchar"218$}}
    \raise 2.0pt\hbox{$\mathchar"13E$}}}
\newcommand{\oiiiw}{\mbox{[\ion{O}{3}] $\lambda$5007} $\,$}

\slugcomment{ApJ accepted}
\shortauthors{Comerford \& Huber}
\shorttitle{Supermassive Black Hole Accretion Rates and Mass Growth During Galaxy Mergers}

\begin{document}

\title{Supermassive Black Hole Accretion Rates and Mass Growth During Galaxy Mergers}

\author{Julia M. Comerford\altaffilmark{1} and Maggie C. Huber\altaffilmark{1}}

\affil{$^1$Department of Astrophysical and Planetary Sciences, University of Colorado, Boulder, CO 80309, USA}

\begin{abstract}

Galaxy mergers induce tidal torques that concentrate gas in the centers of merging galaxies, triggering accretion onto their supermassive black holes (SMBHs). However, the accretion rates and subsequent SMBH mass growth during galaxy mergers have not been well measured observationally. We address this gap using a sample of close galaxy pairs at $z \leq 0.2$ in the Sloan Digital Sky Survey, where one galaxy in each pair hosts a broad-line active galactic nucleus (AGN) for which we can measure a robust SMBH mass using the single-epoch virial method. These SMBH mass estimates enable a direct measurement of the Eddington ratio, and we find that the median Eddington ratio of AGNs in galaxy mergers is 1.2 times higher than that of AGNs in nonmergers. Eddington ratios are also systematically higher in major mergers, secondary galaxies, and SMBHs that are undermassive relative to the stellar bulge mass. In fact, we find that the most undermassive SMBHs have the highest Eddington ratios. We also find that a SMBH in a galaxy merger grows in mass by a median of 22\% during an accretion episode. Such an accretion event during a galaxy merger drives the typical SMBH mass ratio up by 4\%. Our results are significant because they imply higher SMBH spins, stronger gravitational waves from SMBH binaries detected by pulsar timing arrays and LISA, higher velocity gravitational-wave recoil kicks from merged SMBHs, and aid in the buildup of surprisingly massive, high redshift SMBHs detected by the James Webb Space Telescope.

\end{abstract}  

\section{Introduction}
\label{intro}

The coevolution of galaxies and their supermassive black holes (SMBHs) results in tight observational correlations between SMBH mass and stellar bulge mass ($M_\bullet-M_{bulge}$), as well as SMBH mass and stellar bulge velocity dispersion ($M_\bullet-\sigma$; e.g., \citealt{FE00.1, GE00.1, HA04.1, HE14.1}).  Galaxy mergers help establish this coevolution, since gravitational torques produced by galaxy mergers drive central inflows of gas that build up both the bulge stellar mass and the SMBH mass (e.g., \citealt{PE07.1, SO15.1, CA22.2}).  

While simulations predict that SMBH growth peaks during galaxy mergers (e.g., \citealt{BL13.1,HO14.1,LI23.1}), the observations are still in disagreement about whether merger-driven accretion is the primary mode of SMBH growth (e.g., \citealt{VI11.1,TR12.1,SI21.1}).  An even greater unknown is whether SMBH growth outpaces stellar bulge growth, bulge growth outpaces SMBH growth, or if the two grow in lockstep during galaxy mergers.

Understanding the inflows of gas onto SMBHs during galaxy mergers is essential for many areas of astrophysics. For example, galaxy mergers bring together SMBH binaries, which produce gravitational waves detectable by pulsar timing arrays and by the Laser Interferometer Space Antenna (LISA; \citealt{AM17.1}). The integrated emission from the full population of binary SMBHs over cosmic time produces a gravitational wave background, and compelling evidence for this gravitational wave background has emerged from all major pulsar timing array collaborations (e.g., \citealt{AG23.1, EP23.1, RE23.1, XU23.1}). However, the observed signal has a higher amplitude than expected from current cosmological models of SMBH binaries (e.g., \citealt{ZH19.1, MI21.1, IZ22.1, AG23.2}), calling into question the SMBH binary models themselves. 

Current models of binary SMBHs assume that the SMBH mass ratio $q_\bullet$ does not change as a binary evolves through a galaxy merger (e.g., \citealt{SE13.1,IZ24.1}). However, evolving SMBH masses and SMBH mass ratios due to gas accretion during mergers would alter the amplitude of the gravitational waves emitted by the SMBH binaries. This effect is amplified at the higher redshifts that LISA is sensitive to, as more gas is available to SMBHs in galaxy mergers at these earlier cosmic times. 

After the binary SMBHs coalesce, a gravitational-wave recoil can impart a large velocity kick to the resultant merged SMBH (e.g., \citealt{PE62.1, BE73.1}). The magnitude of the velocity of this kick depends strongly on the SMBH spin parameters, spin alignment, and mass ratio $q_\bullet$ (e.g., \citealt{SC07.1, BL08.1}), so that if the spin and/or $q_\bullet$ change during a galaxy merger that would have a direct effect on the cosmological population of kicked SMBHs.

SMBH mass growth during galaxy mergers could also help explain how a population of massive black holes assembled so quickly at  early cosmic times, as revealed by James Webb Space Telescope (JWST) observations (e.g., \citealt{PA23.1, MA24.1}).
Mergers dominate early black hole growth (e.g., \citealt{BH25.1}) and these mergers trigger accretion onto the black holes that builds up their masses (e.g., \citealt{TR24.1}).

The growth of the SMBH relative to the galaxy bulge can also have a ripple effect on cosmological simulations that are tied to local SMBH-bulge relations (e.g., \citealt{KH15.1, TR17.1, TE20.1}). An understanding of how SMBHs grow relative to the bulge in galaxy mergers would enable more nuanced and accurate SMBH-bulge relations to calibrate simulations.

In this paper, we consider whether galaxy mergers enhance accretion rates onto SMBHs. Since accretion rate measurements depend on SMBH mass, and SMBH mass measurements are difficult to obtain for large, nonlocal samples of galaxies, previous observational studies have relied on proxies of the Eddington ratio instead. These studies assumed that the SMBH mass scales with some host galaxy property, such as the stellar mass or  bulge luminosity. The Eddington ratio can then be approximated as the ratio of the AGN bolometric luminosity to the host galaxy property (e.g., \citealt{CO15.1, BA23.1}). 

Here, we use more direct measurements of the SMBH mass instead. Since scaling relations such as $M_\bullet-M_{bulge}$ and $M_\bullet-\sigma$ may evolve during galaxy mergers in as-yet undetermined ways, we need independent measurements of SMBH masses for our study. Direct stellar or gas dynamical SMBH mass measurements are difficult to make outside the local universe, and reverberation mapping based SMBH masses exist for some quasars, but the high AGN luminosities then make it difficult to measure stellar bulge properties. Traditional single-epoch (SE) virial SMBH masses from broad emission lines (BLs) would be suitable, but they are calibrated to $M_\bullet-\sigma$ and therefore are not independent SMBH mass measurements. However, recent observational and modeling advances have enabled new single-epoch virial SMBH mass recipes that are independent of SMBH-galaxy scaling relations (e.g., \citealt{SH24.1, WO26.1}). Instead, they depend dynamical modeling of the broad line region (BLR).

In this study, we use these single-epoch virial SMBH mass estimates for a sample of broad-line AGNs in close galaxy pairs in the Sloan Digital Sky Survey (SDSS; \citealt{AB09.1}). This enables us to directly measure the Eddington ratios of these AGNs and directly study the effect of galaxy mergers on Eddington ratios and SMBH mass growth. By using measurements of the bulge masses of the galaxies, we can also track whether the SMBHs are overmassive or undermassive relative to expectations from $M_\bullet-M_{bulge}$ (and therefore whether the SMBH outpaces the bulge, the bulge outpaces the SMBH, or they grow in lockstep) as the galaxy merger progresses.

This paper is organized as follows. In Section~\ref{sample}, we present our SDSS galaxy sample. In Section~\ref{mergers}, we examine the Eddington ratios of AGNs in galaxy mergers as opposed to AGNs in nonmergers. In Section~\ref{fEdd_under_over}, we determine whether the Eddington ratio correlates with how undermassive or overmassive a SMBH is relative to expectations from $M_\bullet-M_{bulge}$. In Section~\ref{smbh_mass_growth}, we measure the amount of SMBH mass growth that occurs due to accretion during galaxy mergers. In Section~\ref{qbh}, we fit the relations between SMBH mass ratio and galaxy stellar mass ratio.  In Section~\ref{spin}, we examine the impact the accreted gas has on the spins of the SMBHs. In Section~\ref{discussion}, we discuss the implications of our results for gravitational waves produced by binary SMBHs that are detectable by pulsar timing arrays and LISA, the velocity of gravitational-wave kicks from the merged SMBHs, and the build up of massive SMBHs detected by JWST at high redshifts. Finally, Section~\ref{conclusions} summarizes our conclusions.

Throughout this work, we assume a Hubble constant $H_0 =70$ km s$^{-1}$ Mpc$^{-1}$, $\Omega_m=0.3$, and $\Omega_\Lambda=0.7$.

\section{The Galaxy and Broad-line AGN Sample}
\label{sample}

We use SDSS as our dataset because it provides the largest galaxy survey with uniform imaging and spectroscopy. Both imaging and spectroscopy are required for the bulge mass measurements, galaxy pair identifications, and AGN broad line measurements that we require. Specifically, we use the catalog from \cite{HU26.2}, which is a mass complete catalog of SDSS DR7 galaxies with total stellar mass $M_* > 10^{8.9} M_\odot$ and redshift $0.02 \leq z \leq 0.2$. 

The catalog's bulge masses $M_{bulge}$ and total stellar masses $M_*$ are from the bulge-disk decompositions and corresponding mass measurements of \cite{ME14.2}. The \cite{HU26.2} catalog also includes stellar bulge velocity dispersions $\sigma$, which were measured by applying aperture corrections \citep{BE11.2} to the SDSS spectroscopic velocity dispersions.

The close galaxy pairs in the catalog were identified by line-of-sight velocity separations $\Delta v < 500\mathrm{\ km \ s}^{-1}$, projected physical separations $5 < r_p\mathrm{\ (kpc)} < 100$, and galaxy stellar mass ratios $0.1 < q_{gal} < \mathbf{1}$. The catalog includes a weight for each galaxy pair that is measured from $\Delta v$, $r_p$, $q_{gal}$, and $z$ \citep{OL21.1}, where the weight corresponds to the probability that the galaxy pair is actually a merger and not a chance projection. Further, the \cite{HU26.2} catalog cross matches to the broad-line AGN catalog of \cite{LI19.1}, which used SDSS spectra to identify H$\alpha$ and H$\beta$ broad lines. We measure the AGN bolometric luminosity $L_{bol}$ of each broad-line AGN by applying the bolometric correction from \cite{RU12.2} to the continuum luminosity at restframe 5100 \AA \, that was measured in \cite{LI19.1}.

A key part of our analysis depends on having SMBH masses that are measured independently of SMBH-galaxy scaling relations. In place of using traditional single-epoch virial SMBH masses from broad emission lines that are calibrated to $M_\bullet-\sigma$, we use a new single-epoch virial recipe that is pinned to dynamical models of the BLR and is independent of SMBH-galaxy scaling relations \citep{WO26.1}. We use the single-epoch SMBH masses that were calculated for the \cite{LI19.1} broad-line AGNs by \cite{HU26.2}. To measure these single-epoch SMBH masses $M_{\bullet, BLR}$, \cite{HU26.2} used the \cite{WO26.1} H$\beta$ single epoch virial estimator (since H$\beta$ correlates best with SMBH masses from reverberation mapping; \citealt{SH24.1}) and the virial factor from \cite{WA26.1}.

Overall, our sample consists of 2,300 broad-line AGNs: 2,224 broad-line AGNs that are not in close galaxy pairs (the nonmerger sample) and 76 broad-line AGNs that are in close galaxy pairs (the merger sample). A Kolmogorov-Smirnov test shows that there is no statistically significant difference between the mass distributions of the SMBHs in the AGN merger sample and the SMBHs in the AGN nonmerger sample ($D=0.12$, $p=0.25$). The median SMBH mass of AGNs in mergers ($\tilde{M}_\bullet = 2.2 \times 10^7$ $M_\odot$) is also the same as the median SMBH mass of AGNs in nonmergers ($\tilde{M}_\bullet = 2.2 \times 10^7$ $M_\odot$). Our sample contains no cases of dual broad-line AGNs, in which the companion galaxy also hosts a broad-line AGN. 

For each AGN in our sample, we calculate the Eddington luminosity as
\begin{equation}
\label{eq:lbol}
L_{Edd} =\frac{4 \, \pi \, c \, G \, M_\bullet \, m_p}{\sigma_T} \; ,
\end{equation}
where $m_p$ is the mass of a proton and $\sigma_T$ is the Thomson cross section for scattering. For $M_\bullet$ we use the single-epoch SMBH masses from \cite{HU26.2} as described above.

The Eddington ratio is then
\begin{equation}
f_{Edd} = \frac{L_{bol}}{L_{Edd}}\; ,
\end{equation}
where we use the bolometric luminosity $L_{bol}$ measurements  described above.

The Eddington ratio is also a specific accretion rate, since it is a measurement of the SMBH accretion rate $\dot{M}_\bullet$ relative to the SMBH mass:
\begin{equation}
\label{eq:mdot}
f_{Edd} = \frac{\epsilon c^2 \dot{M}_\bullet}{L_{Edd}} \propto \frac{\dot{M}_\bullet}{M_\bullet} \; ,
\end{equation}
where $\epsilon$ is the efficiency of converting accreted mass into light.

By a crossmatch to the \cite{KA03.1} catalog of narrow-line (NL) AGNs in SDSS, we find three broad-line AGNs where the companion galaxy also hosts a narrow-line AGN. We estimate a bolometric luminosity for each narrow-line AGN using the \oiiiw flux measured by \cite{KA03.2}. First we apply an extinction correction based on the Balmer decrement, which relies on the H$\alpha$ and H$\beta$ flux measurements from \cite{KA03.2}. We then apply a bolometric correction of 600 \citep{HE04.3,KA09.1} to the extinction-corrected \oiiiw luminosity to determine the bolometric luminosity. 

For the most part we do not use these narrow-line AGNs in the analyses that follow because they do not have SMBH mass estimates independent of SMBH-galaxy scaling relations; however, we do incorporate the narrow-line AGNs into Section~\ref{qbh}. 

\section{AGNs in Galaxy Mergers Have Higher Eddington Ratios Than AGNs in Nonmergers}
\label{mergers}

First we consider the Eddington ratios of AGNs in galaxy mergers in comparison to the Eddington ratios of AGNs in nonmergers. We find that the distribution of $f_{Edd}$ for AGNs in mergers skews to higher $f_{Edd}$ values than the distribution of $f_{Edd}$ for AGNs in nonmergers (Figure~\ref{fig:histograms}a). 
The median Eddington ratio of AGNs in mergers ($\tilde{f}_{Edd}=0.101$) is $1.2$ times higher than the median Eddington ratio of AGNs in nonmergers ($\tilde{f}_{Edd}=0.081$). We find that the merger sample exhibits evidence for higher $f_{Edd}$ than the nonmerger sample (one-sided Mann–Whitney U test: $p=0.06$).

Here we have used the one-sided Mann-Whitney U test to determine whether the distribution of Eddington ratios of AGNs in mergers is higher or lower than the distribution of Eddington ratios of AGNs in nonmergers. If the two populations have identical distributions, then the p-value gives the probability of obtaining a Mann-Whitney U statistic at least as extreme in the hypothesized direction (e.g., `higher than') as the one observed. We use this statistic in the analyses that follow throughout this paper.

For the AGNs in nonmergers, we find that the Eddington ratios increase as the galaxy stellar mass decreases. This anticorrelation is weak but statistically significant (Pearson correlation coefficient $r=-0.11$ and corresponding p-value $p=7\times10^{-8}$). This can be understood by lower mass galaxies having higher cold gas fractions (\citealt{GE17.1, CA18.1, SA22.3}). However, the AGNs in mergers show no statistically significant correlation between Eddington ratio and galaxy stellar mass ($r=0.08$, $p=0.5$), suggesting that the galaxy mergers themselves may be important drivers of the accretion.

To further dissect the effect of galaxy mergers on SMBH accretion rates, we analyze the distributions of Eddington ratios for different subtypes of galaxy mergers. In the subsections below, we examine the Eddington ratios of: AGNs in major mergers and AGNs in minor mergers (Section~\ref{majorminor}), AGNs in the primary (more massive) galaxy of the merger and AGNs in the secondary (less massive) galaxy of the merger (Section~\ref{primarysecondary}), and SMBHs that are overmassive relative to $M_\bullet - M_{bulge}$ and SMBHs that are undermassive relative to $M_\bullet - M_{bulge}$ (Section~\ref{overunder}). We also consider the Eddington ratios of AGNs in galaxy mergers as a function of galaxy pair separation (Section~\ref{separation}). Finally, we analyze the Eddington ratios of AGNs across overlapping subcategories of mergers (Section~\ref{overlap}). 

\subsection{Major Mergers Trigger Higher Eddington Ratios}
\label{majorminor}

\begin{figure*}
\centering
\includegraphics[width=0.45\textwidth]{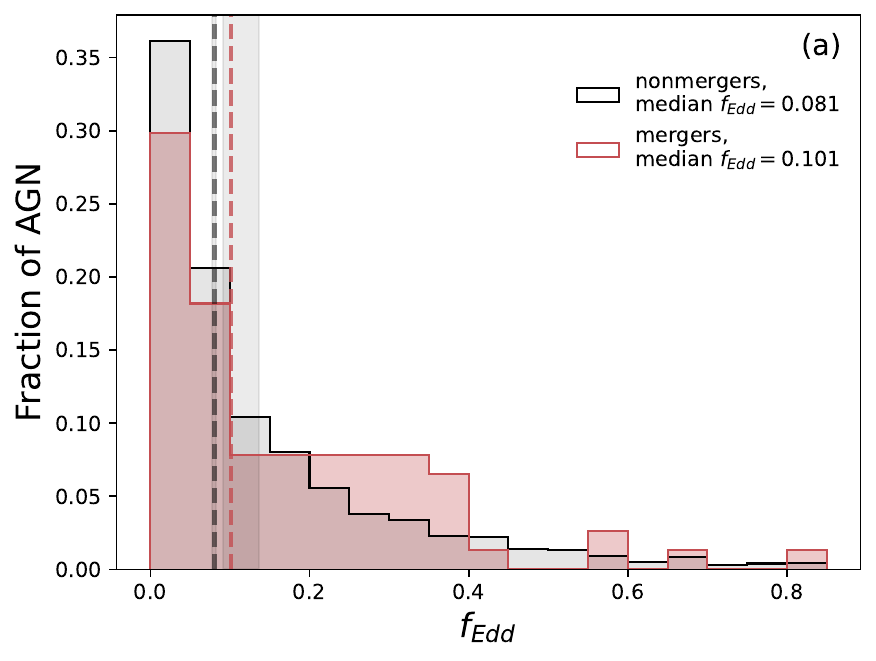}
\includegraphics[width=0.45\textwidth]{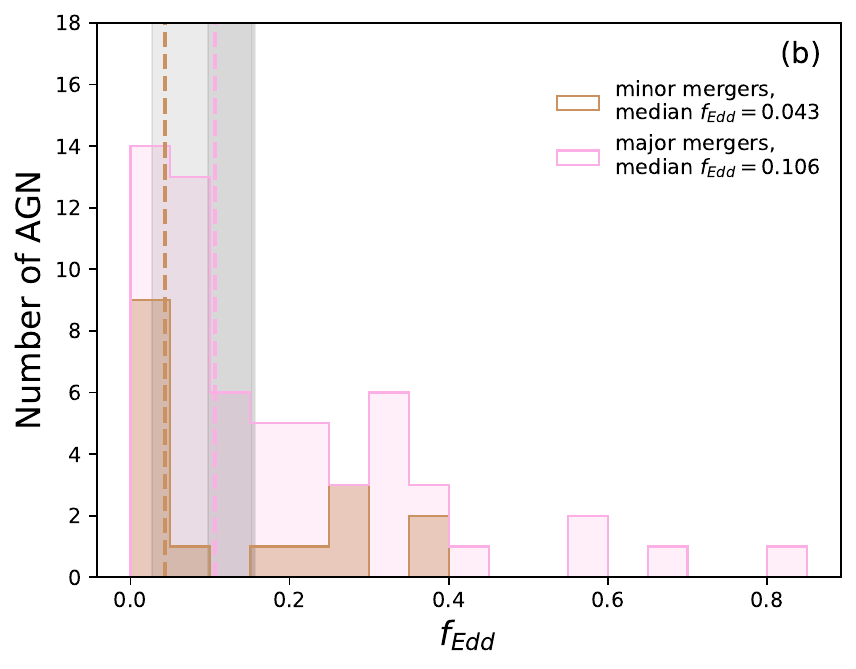}
\includegraphics[width=0.45\textwidth]{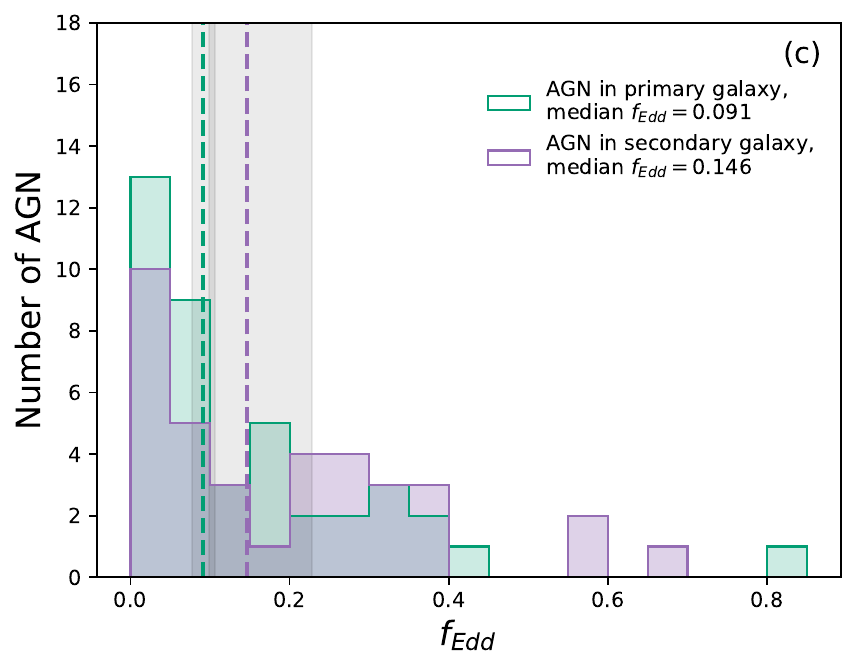}
\includegraphics[width=0.45\textwidth]{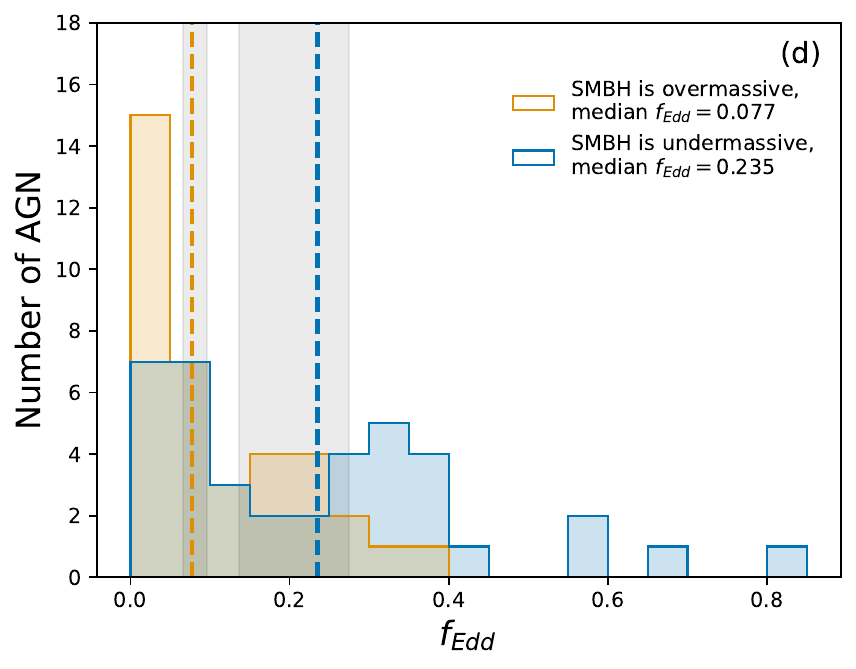}
\caption{Eddington ratio distributions for: (a) AGNs in nonmergers (black) and AGNs in mergers (red); (b) AGNs in minor mergers (brown) and AGNs in major mergers (pink); (c) AGNs in the primary (more massive; light green) and secondary (less massive; purple) galaxy of the galaxy pair; and (d) galaxy mergers hosting SMBHs that are overmassive (orange) and undermassive (light blue) relative to the expected SMBH mass from the $M_\bullet-M_{bulge}$ relation. In each panel the dashed vertical lines illustrate the median Eddington ratio of each sample, and the shaded vertical light grey regions illustrate the bootstrap 68\% confidence intervals on each median; dark grey regions are where the confidence intervals on the medians overlap. In panels a and d, the confidence intervals have no overlap and hence the medians are statistically different from each other.}
\label{fig:histograms}
\end{figure*}

\begin{figure*}
\centering
\includegraphics[width=0.45\textwidth]{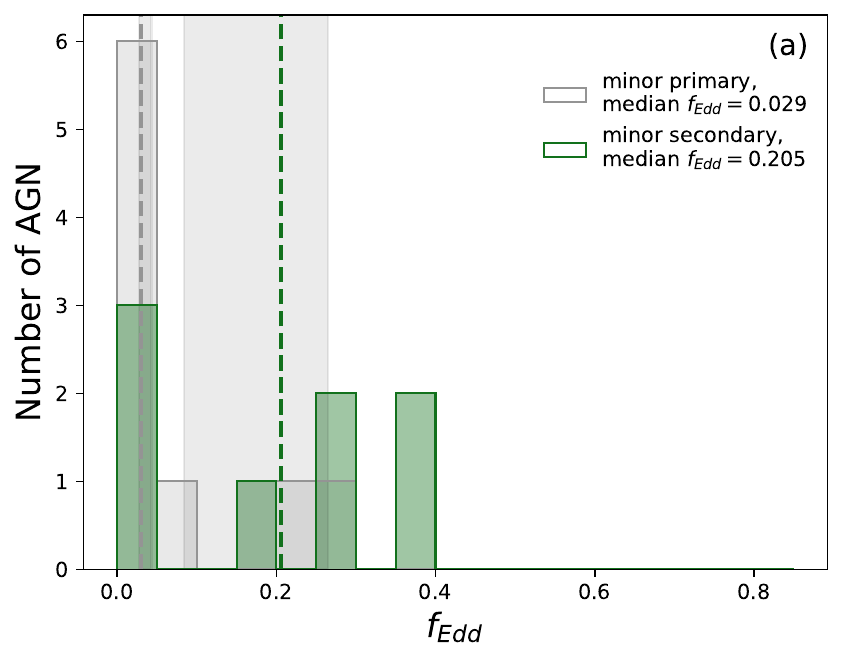}
\includegraphics[width=0.45\textwidth]{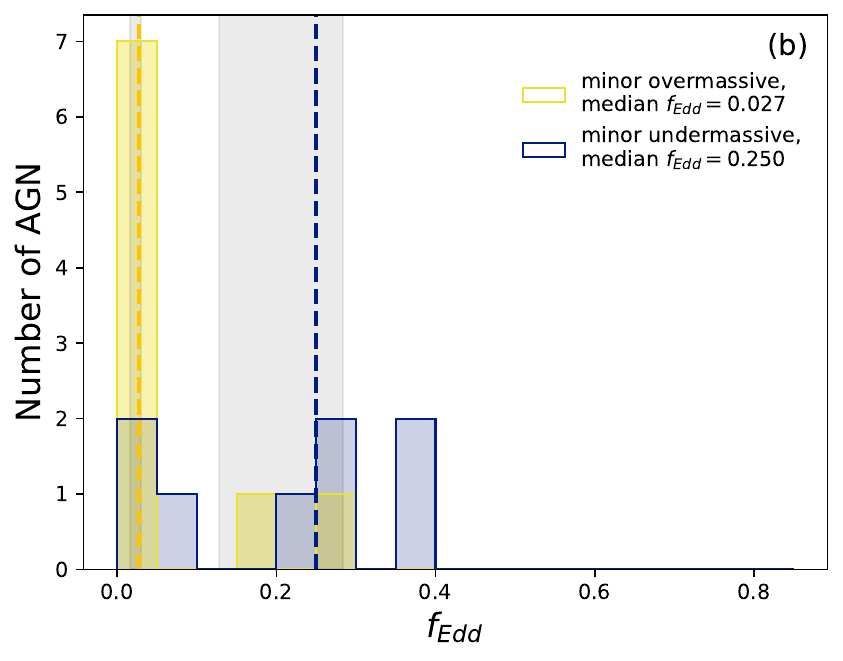}
\includegraphics[width=0.45\textwidth]{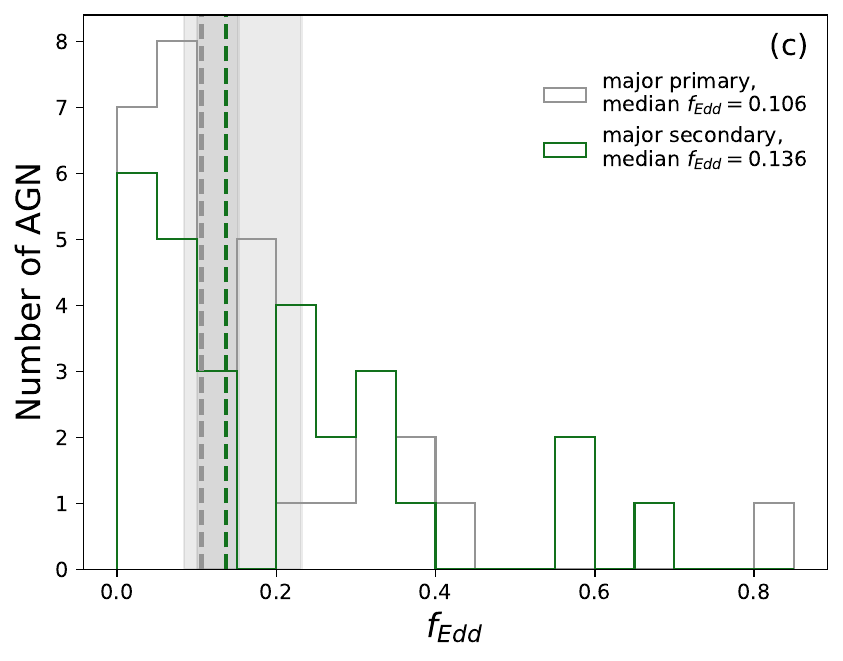}
\includegraphics[width=0.45\textwidth]{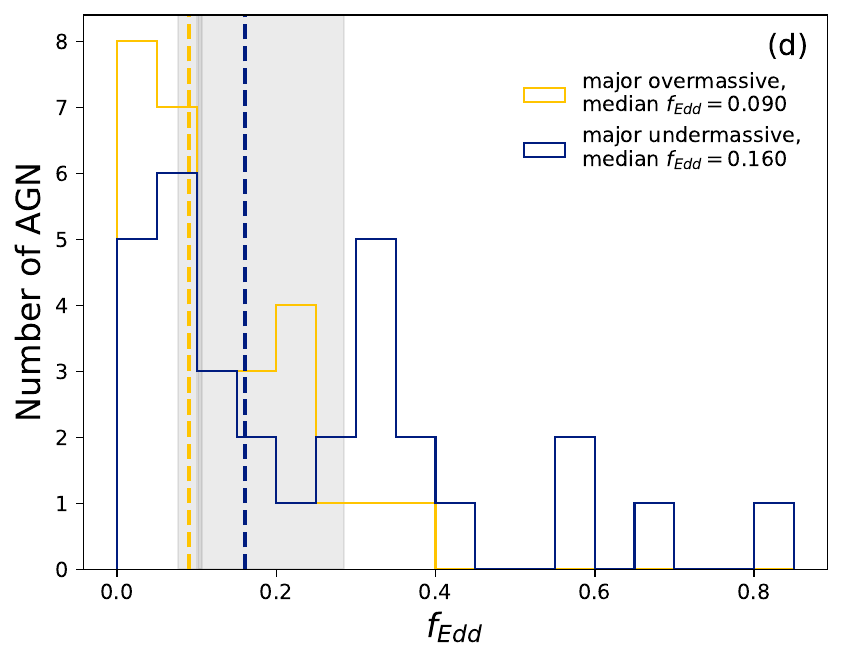}
\caption{Eddington ratio distributions for: (a) AGNs in the primary galaxy (filled grey) and the secondary galaxy (filled dark green) of minor mergers; (b) overmassive SMBHs (filled yellow) and undermassive SMBHs (filled dark blue) in minor mergers; (c) AGNs in the primary galaxy (open grey) and the secondary galaxy (open dark green) of major mergers; (d) overmassive SMBHs (open yellow) and undermassive SMBHs (open dark blue) in major mergers. In each panel the dashed vertical lines illustrate the median Eddington ratio of each sample, and the shaded vertical light grey regions illustrate the bootstrap 68\% confidence intervals on each median; dark grey regions are where the confidence intervals on the medians overlap. Panels a and b have no overlap and hence medians that are statistically different from each other.}
\label{fig:histograms_subsamples}
\end{figure*}

To begin, we divide the galaxy merger population according to the galaxy stellar mass ratio $q_{gal}=M_{*,2}/M_{*,1}$, which is the ratio of the secondary (less massive) galaxy stellar mass to the primary (more massive) galaxy stellar mass. Major mergers are defined as $q_{gal}\geq 0.25$, while minor mergers are defined as $q_{gal}<0.25$. We find that AGNs in major mergers trend towards larger Eddington ratios than AGNs in minor mergers (Figure~\ref{fig:histograms}b). The median Eddington ratio of AGNs in major mergers ($\tilde{f}_{Edd}=0.106$) is $2.5$ times higher than the median Eddington ratio of AGNs in minor mergers ($\tilde{f}_{Edd}=0.043$). We find that the major merger sample exhibits evidence for higher $f_{Edd}$ than the minor merger sample (one-sided Mann-Whitney U test: $p=0.05$). Notably, we find that the majority (14/16) of the highest accreting SMBHs ($f_{Edd}>0.3$) reside in major mergers and only two reside in minor mergers.

\begin{figure*}[!ht]
\begin{center}
\includegraphics[width=0.99\textwidth]{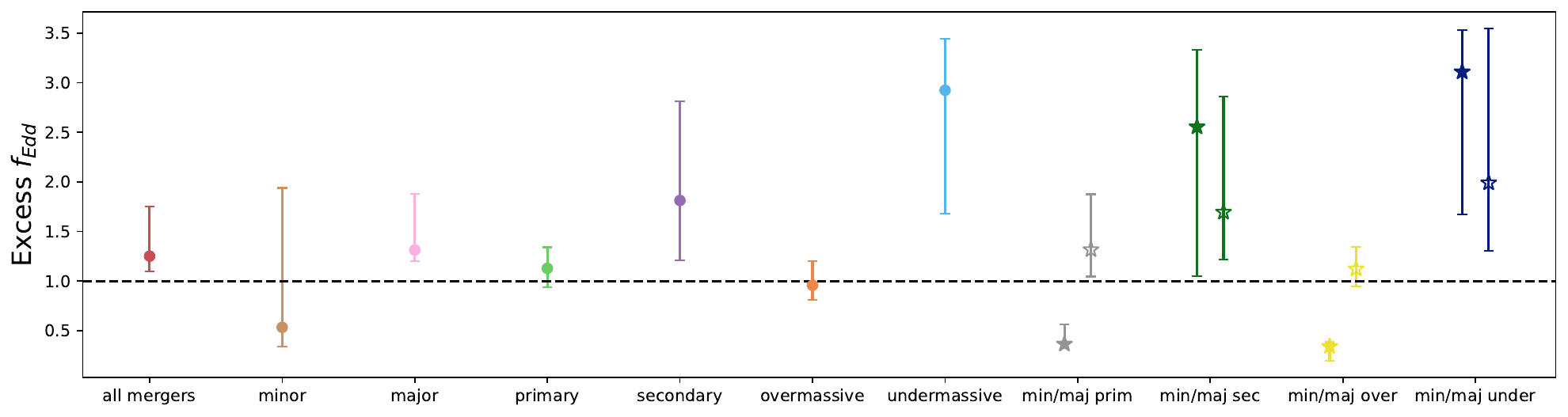}
\end{center}
        \caption{Excess Eddington ratios for all mergers (red circle), minor and major mergers (brown and pink circles, respectively), primary and secondary galaxies (light green and purple circles, respectively), and overmassive and undermassive SMBHs (orange and light blue circles, respectively). The minor mergers (filled stars) and major mergers (open stars) are further subdivided into minor merger primary galaxies (filled grey star) and major merger primary galaxies (open grey star); minor merger secondary galaxies (filled dark green star) and major merger secondary galaxies (open dark green star); minor merger overmassive SMBHs (filled yellow star) and major merger overmassive SMBHs (open yellow star); and minor merger undermassive SMBHs (filled dark blue star) and major merger undermassive SMBHs (open dark blue star).
        Excess $f_{Edd}$ is the ratio of the median $f_{Edd}$ of the AGNs in the sample of mergers to the median $f_{Edd}$ of AGNs in nonmergers. An excess $f_{Edd}$ of 1 (dashed horizontal line) indicates that there is no difference between the median $f_{Edd}$ of the AGNs in the merger and nonmerger samples. An excess $f_{Edd}$ greater than 1 indicates an excess in $f_{Edd}$ relative to nonmergers, while an excess $f_{Edd}$ less than 1 indicates a decrement in $f_{Edd}$ relative to nonmergers. The error bars show the $16-84$\% percentiles of the distributions. The largest $f_{Edd}$ excesses are in the undermassive SMBHs in minor mergers (excess 3.11) and in undermassive SMBHs overall (excess 2.92).} 
        \label{fig:fexcess}
\end{figure*}

As another comparison of $f_{Edd}$ between the sample of AGNs in mergers and the sample of AGNs in nonmergers, we define excess $f_{Edd}$ as the ratio of the median $\tilde{f}_{Edd}$ of the AGNs in the sample of mergers to the median $\tilde{f}_{Edd}$ of AGNs in nonmergers: Excess $f_{Edd}$ $= \tilde{f}_{Edd, \mathrm{mergers}} / \tilde{f}_{Edd, \mathrm{nonmergers}}$. We determine excess $f_{Edd}$ values for the total sample of mergers, the subsample of major mergers, and the subsample of minor mergers, as shown in Figure~\ref{fig:fexcess}. The total sample of mergers has an excess $f_{Edd}$ of 1.25, or a 25\% larger median $\tilde{f}_{Edd}$ value than the median $\tilde{f}_{Edd}$ of AGNs in nonmergers. Major mergers have an even higher excess $f_{Edd}$ (1.31), whereas minor mergers have an excess $f_{Edd}$ of 0.53 (actually a decrement), which indicates that minor mergers have Eddington ratios that are typically smaller than those of AGNs in nonmergers. 

The excess $f_{Edd}$ that we measure for AGNs in mergers is consistent with the excess measured for SMBHs in mergers in the IllustrisTNG cosmological simulations in our redshift range (excess of $\sim 1.3$; \citealt{SC25.1}). Further, our result that major mergers activate higher Eddington ratios than minor mergers is also supported by predictions from simulations of SMBH accretion during galaxy mergers (e.g., \citealt{YA19.1, SC25.1}).

\subsection{Eddington Ratios Are Higher for AGNs in the Secondary Galaxy}
\label{primarysecondary}

In addition to the different roles of minor and major mergers in driving gas onto SMBHs, AGN accretion during galaxy mergers may also be affected by whether the AGN resides in the primary (more massive) or secondary (less massive) galaxy in the mergers.
We find that AGNs in the secondary galaxy tend to have larger Eddington ratios than AGNs in the primary galaxy (Figure~\ref{fig:histograms}c). The median Eddington ratio of AGNs in secondary galaxies ($\tilde{f}_{Edd}=0.146$) is $1.6$ times higher than the median Eddington ratio of AGNs in primary galaxies ($\tilde{f}_{Edd}=0.091$). We find that the secondary galaxy sample exhibits weak evidence for higher $f_{Edd}$ than the primary galaxy sample (one-sided Mann-Whitney U test: $p=0.14$).

We also measure the excess $f_{Edd}$ (as defined in Section~\ref{majorminor}) of AGNs in secondary and primary galaxies relative to AGNs in nonmergers. AGNs in secondary galaxies have a higher excess $f_{Edd}$ (1.81, or 81\% larger median $\tilde{f}_{Edd}$ than the median $\tilde{f}_{Edd}$ of AGNs in nonmergers) than AGNs in primary galaxies (excess $f_{Edd}$ of 1.13; Figure~\ref{fig:fexcess}).

Our results are consistent with those of hydrodynamical merger simulations, which found the most elevated rates of SMBH accretion in secondary galaxies \citep{CA11.1, VA12.1, CA15.1}. The SMBH in the secondary galaxy accretes at a higher Eddington fraction until the secondary galaxy’s gas is lost to ram pressure stripping \citep{CA15.1}. Other observational studies have also found that the SMBH in the secondary galaxy accretes with a higher Eddington ratio \citep{CO15.1, BA23.1}. Higher Eddington ratios in secondary galaxies could be explained by the secondary galaxies having higher gas fractions, and/or by the stronger gravitational instabilities that secondary galaxies experience during galaxy mergers.

\subsection{Undermassive Black Holes in Galaxy Mergers Have Higher Eddington Ratios}
\label{overunder}

Because our sample includes single-epoch virial SMBH masses that are measured independently of SMBH-galaxy scaling relations, we can also determine whether the single-epoch virial SMBH masses are overmassive or undermassive relative to the SMBH masses predicted by the $M_\bullet - M_{bulge}$ scaling relation. This comparison is useful because it demonstrates how SMBH-galaxy coevolution is affected during galaxy mergers. For the predicted SMBH mass we use the $M_\bullet - M_{bulge}$ relation for nonmergers in \cite{HU26.2}. This relation was measured using our parent population of SDSS galaxies with single-epoch virial SMBH masses (Section~\ref{sample}), making it particularly well suited for the comparison here. 

Of the 76 AGNs in galaxy mergers, we find that 39 are undermassive SMBHs and 37 are overmassive SMBHs. The undermassive SMBHs have higher Eddington ratios, with a median value ($\tilde{f}_{Edd}=0.235$) that is $3.1$ times higher than the median Eddington ratio of overmassive SMBHs ($\tilde{f}_{Edd}=.077$; Figure~\ref{fig:histograms}d). We find that the undermassive SMBH sample exhibits strong evidence for higher $f_{Edd}$ than the overmassive SMBH sample (one-sided Mann-Whitney U test: $p=0.001$).

As Figure~\ref{fig:fexcess} shows, the excess $f_{Edd}$ relative to nonmergers is much higher for undermassive SMBHs (excess $f_{Edd}$ = 2.92) than for overmassive SMBHs (excess $f_{Edd}$ = 0.958). Overall, the undermassive SMBHs are in a phase of `catch up', with high accretion rates to help them return to the fiducial $M_\bullet - M_{bulge}$ relation. We explore this further in Section~\ref{fEdd_under_over}.

\subsection{Eddington Ratio Does Not Significantly Depend on Galaxy Pair Separation}
\label{separation}

To determine if there is a dependence of Eddington ratio on galaxy pair separation, we calculate the Pearson correlation coefficient and corresponding p-value. We do this for all AGNs in mergers, as well as for different subsets of AGNs in mergers: AGNs in major mergers, AGNs in minor mergers, AGNs in primary galaxies, AGNs in secondary galaxies, undermassive SMBHs in mergers, and overmassive SMBHs in mergers. We find some evidence of correlation of the Eddington ratio with galaxy pair separation for the parent population of AGNs in mergers ($p=0.06$), AGNs in major mergers ($p=0.07$), and AGNs in secondary galaxies ($p=0.05$). For the other subpopulations listed above, we find p-values $p>0.1$, indicating that there are no significant correlations between $f_{Edd}$ and galaxy pair separation for these subpopulations. 

This result is consistent with the findings of hydrodynamical simulations, which uncover no significant changes in the SMBH accretion rate with galaxy separation \citep{CA15.1, SC25.1}. It may be that the Eddington ratio increases during pericenter passages during the galaxy merger (e.g., \citealt{YA19.1, PR21.1}), but because pericenter passages presumably translate to different separations for each galaxy pair, any such effect may be washed out in our data.

From an observational standpoint, studies have found that the fraction of AGNs in galaxy mergers does increase as the galaxy pair separation decreases, particularly for projected separations $< 20$ kpc (e.g., \citealt{BA17.1, ST21.1, BA23.1}), and that later merger stages in general have larger AGN fractions (e.g., \citealt{EL13.1, FU18.1, ST23.1}). However, this does not appear to correspond to an increase in Eddington ratio with later merger stages, at least not for the projected separations $>5$ kpc that we probe here. 

\subsection{Eddington Ratios of AGNs in Overlapping Categories of Mergers}
\label{overlap}

Given our results on the Eddington ratios for AGNs in the individual categories of minor and major mergers, primary and secondary galaxies, and undermassive and overmassive SMBHs, we now consider the interdependencies between these categories. We analyze minor mergers in Section~\ref{minorsecondary} and major mergers in Section~\ref{majorundermassive}.

\subsubsection{In Minor Mergers, Undermassive SMBHs and SMBHs in the Secondary Galaxy Have the Highest Eddington Ratios}
\label{minorsecondary}

In minor galaxy mergers, we find a large difference between the Eddington ratios of AGNs in the secondary galaxy relative to the Eddington ratios of AGNs in the primary galaxy (Figure~\ref{fig:histograms_subsamples}a). The median $f_{Edd}$ of AGNs in the secondary galaxy of minor mergers (0.205) is 7.1 times larger than the median $f_{Edd}$ of AGNs in the primary galaxy of minor mergers (0.029). We find that, for minor mergers, the secondary galaxy sample exhibits weak evidence for higher $f_{Edd}$ than the primary galaxy sample (one-sided Mann-Whitney U test: $p=0.19$). The excess $f_{Edd}$ of AGNs in the secondary galaxy of minor mergers relative to nonmergers is also high (excess $f_{Edd}$ = 2.55). In contrast, the AGNs in the primary galaxy of minor mergers have a decrement in $f_{Edd}$ (excess $f_{Edd}$ = 0.37; Figure~\ref{fig:fexcess}). 

However, the largest difference in the Eddington ratios in minor mergers is between  undermassive and overmassive SMBHs (Figure~\ref{fig:histograms_subsamples}b). In minor mergers, SMBHs that are undermassive relative to the expected SMBH mass from $M_\bullet - M_{bulge}$ have a median $f_{Edd}$ (0.250) that is 9.3 times higher than the median $f_{Edd}$ of SMBHs that are overmassive (0.027). We find that, for minor mergers, the undermassive SMBH sample exhibits evidence for higher $f_{Edd}$ than the overmassive SMBH sample (one-sided Mann-Whitney U test: $p=0.02$). Correspondingly, undermassive SMBHs in minor mergers have a large excess $f_{Edd}$ (3.11) while overmassive SMBHs in minor mergers have a decrement in $f_{Edd}$ (excess $f_{Edd}$ = 0.34; Figure~\ref{fig:fexcess}). 

We note that the two highest Eddington ratios in the minor merger population ($f_{Edd} =[0.39, 0.37]$) both belong to undermassive SMBHs in secondary galaxies; see Section~\ref{underover}.

The trend of higher $f_{Edd}$ in secondary galaxies is supported by simulations of galaxy mergers. For minor mergers, the significant difference in mass between the primary and the secondary galaxy means that the primary galaxy exerts strong gravitational torques on the secondary galaxy, while the primary remains essentially undisturbed. This results in strong gas inflow onto the secondary and weak inflow onto the primary \citep{CA15.1}. Thus, minor mergers take unequal mass SMBH pairs and drive them closer to equal mass, by building up the secondary SMBH.

\subsubsection{Major Mergers Exhibit Similar $f_{Edd}$ Trends as Minor Mergers, Only to a Lesser Degree}
\label{majorundermassive}

We find that major mergers of galaxies exhibit similar trends as the minor mergers (higher $f_{Edd}$ in undermassive SMBHs than overmassive SMBHs; higher $f_{Edd}$ in secondary galaxies than primary galaxies), only the differences in $f_{Edd}$ are not as pronounced.

In major mergers, SMBHs that are undermassive relative to the expected SMBH mass from $M_\bullet - M_{bulge}$ have a median $f_{Edd}$ (0.160) that is 1.8 times higher than the median $f_{Edd}$ of SMBHs that are overmassive (0.090). We find that, for major mergers, the undermassive SMBH sample exhibits evidence for higher $f_{Edd}$ than the overmassive SMBH sample (one-sided Mann-Whitney U test: $p=0.02$). Correspondingly, undermassive SMBHs in major mergers have a larger excess $f_{Edd}$ (1.99) than overmassive SMBHs in major mergers (excess $f_{Edd}$ = 1.12).

The median $f_{Edd}$ of AGNs in the secondary galaxy of major mergers (0.136) is 1.3 times larger than the median $f_{Edd}$ of AGNs in the primary galaxy of major mergers (0.106). We find that, for major mergers, the AGNs in secondary galaxies exhibit little evidence for higher $f_{Edd}$ than the AGNs in primary galaxies (one-sided Mann-Whitney U test: $p=0.22$). The excess $f_{Edd}$ of AGNs in the secondary galaxy of major mergers relative to nonmergers is higher (excess $f_{Edd}$ = 1.70) than the excess $f_{Edd}$ of AGNs in the primary galaxy of major mergers (excess $f_{Edd}$ = 1.32). 

An important difference that we find between major and minor mergers is that for the major mergers, there are no decrements in $f_{Edd}$ as there are for the minor mergers. In major mergers overall, the AGNs have excess $f_{Edd}$ relative to AGNs in nonmergers. This is because in major mergers the masses of the two merging galaxies are similar, enabling the merger to drive strong gas inflows onto both SMBHs \citep{CA15.1}. In fact, this plays out in our data in another way: there are three dual AGN systems in our sample (where there is a broad-line AGN in one galaxy and a narrow-line AGN in the other galaxy; Section~\ref{sample}), and all three dual AGNs are in major mergers. 

In major mergers, if there are similar gas flows driven onto both SMBHs, then the smaller mass SMBH will have the higher $f_{Edd}$ (Equation~\ref{eq:mdot}). As a result, the undermassive SMBHs in major mergers have higher $f_{Edd}$. Thus, we find that major mergers help build the undermassive SMBHs back up and drive them toward the fiducial $M_\bullet - M_{bulge}$ relation.

Just as in minor mergers, the primary galaxies in major mergers exert stronger gravitational torques on the secondary galaxies, leading the secondary galaxies to have stronger gas inflows and higher $f_{Edd}$. The mass difference between primary and secondary galaxies is less pronounced in major mergers, which is why there is not as large a difference in $f_{Edd}$ in primary vs. secondary galaxies in major mergers than in minor mergers.

\section{Eddington Ratio Correlates with Distance from the $M_\bullet - M_{bulge}$  Relation}
\label{fEdd_under_over}

The question of whether Eddington ratio correlates with the undermassiveness or overmassiveness of a SMBH has been poorly constrained by observations to date. There have been some studies that compared Eddington ratios and the SMBH masses relative to expectations from $M_\bullet - \sigma$, but their results are in tension. One study of 173 broad-line AGNs at $z<0.08$ found that Eddington ratios increase as the offset from the $M_\bullet - \sigma$ relation increases for undermassive SMBHs \citep{CA23.1}, while another study of 42 broad-line AGNs at $z<0.1$ found no correlation between the degree of offset from the $M_\bullet - \sigma$ relation and Eddington ratio \citep{MO24.1}. Part of the reason for these discrepant results may be the relatively small populations of broad-line AGNs used. 

While the presence of an AGN has been found to bias measurements of $\sigma$ (e.g., \citealt{GR06.2, HA12.2}), the stellar bulge masses of active galaxies fit with an AGN (point spread function) component have been found to be consistent with the stellar bulge masses fit without an AGN component (for non-quasar active galaxies; e.g., \citealt{ST24.1}). The velocity dispersions and stellar bulge masses in our catalog do not account for possible contamination from AGNs. Based on the studies referenced above, we opt to use stellar bulge masses ($M_\bullet - M_{bulge}$) rather than velocity dispersions ($M_\bullet - \sigma$) for the analyses that follow (see also \citealt{HU26.2}).

Here, we use a sample of 2,300 broad-line AGNs at $z \leq 0.2$ to measure trends in the Eddington ratio when compared to $M_{\bullet, BLR}/M_{\bullet, M-Mbulge}$, which is the ratio of the single-epoch virial SMBH mass to the predicted SMBH mass from the $M_\bullet - M_{bulge}$ relation for nonmergers in \cite{HU26.2}.  The $M_{\bullet, BLR}/M_{\bullet, M-Mbulge}$ ratio is useful because it quantifies how overmassive ($M_{\bullet, BLR}/M_{\bullet, M-Mbulge} > 1$) or undermassive ($M_{\bullet, BLR}/M_{\bullet, M-Mbulge} < 1$) the SMBH is relative to expectations from $M_\bullet - M_{bulge}$. 

First, we find that the fractions of AGNs that are undermassive and overmassive SMBHs are the $\sim$same between the merger ($51.3\%$ undermassive, $48.7\%$ overmassive) and nonmerger ($51.6\%$ undermassive, $48.4\%$ overmassive) populations. Overall, the undermassive AGNs in mergers are more undermassive (median $M_{\bullet, BLR}/M_{\bullet, M-Mbulge} =0.35$) than the undermassive AGNs in nonmergers (median $M_{\bullet, BLR}/M_{\bullet, M-Mbulge} =0.43$). The inverse is true for overmassive SMBHs: the overmassive AGNs in mergers are less overmassive (median $M_{\bullet, BLR}/M_{\bullet, M-Mbulge} =2.12$) than the overmassive AGNs in nonmergers (median $M_{\bullet, BLR}/M_{\bullet, M-Mbulge} =2.47$). The statistical evidence for undermassive AGNs in mergers being more undermassive (one-sided Mann-Whitney U test: $p = 0.38$) than undermassive AGNs in nonmergers, and for overmassive AGNs in mergers being less overmassive (one-sided Mann-Whitney U test: $p = 0.16$) than overmassive AGNs in nonmergers is weak. Overall we find no strong evidence for evolution of the $M_\bullet - M_{bulge}$ relation during galaxy mergers, but we do find hints that the stellar bulge mass may outpace the SMBH mass for AGNs in galaxy mergers as compared to AGNs in nonmergers.

\begin{figure}[t]
\begin{center}
\includegraphics[width=0.73\linewidth]{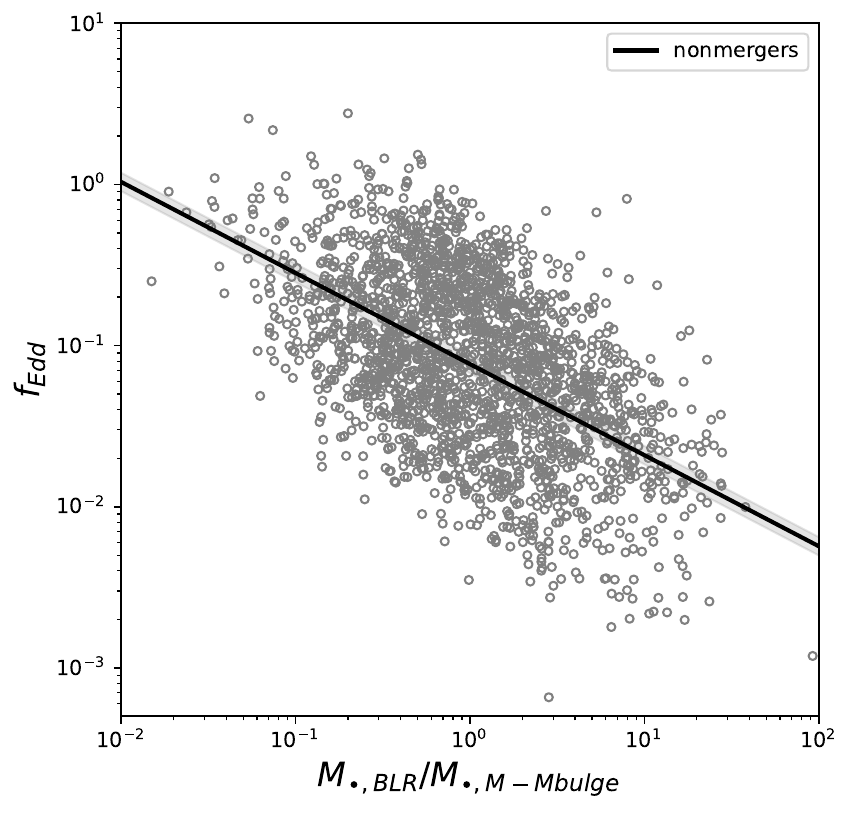} 
\includegraphics[width=0.73\linewidth]{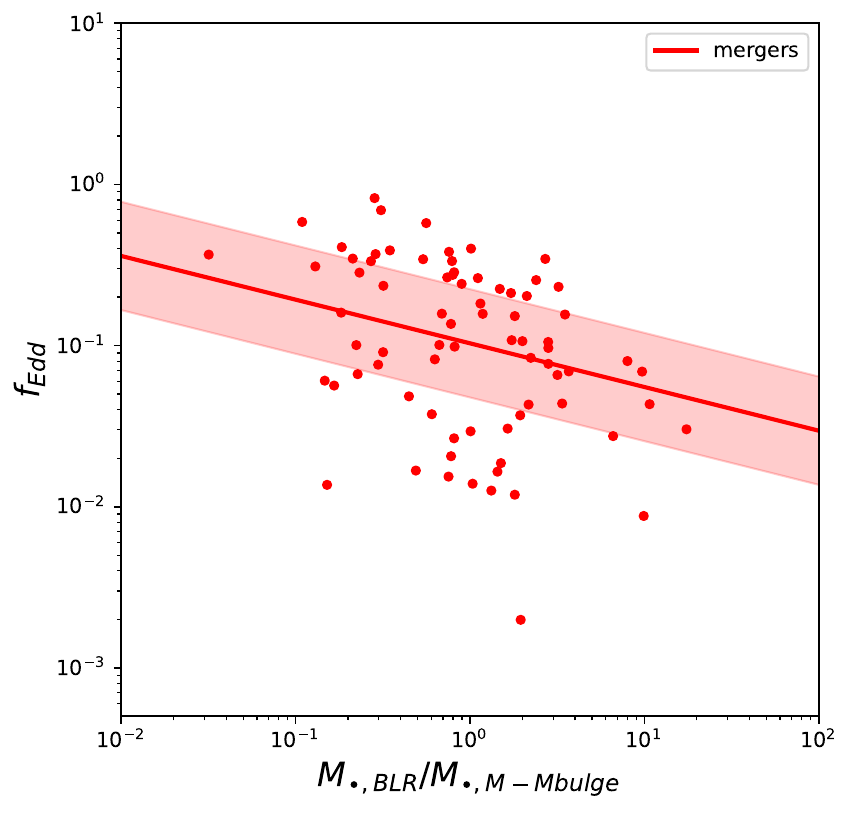} 
\includegraphics[width=0.73\linewidth]{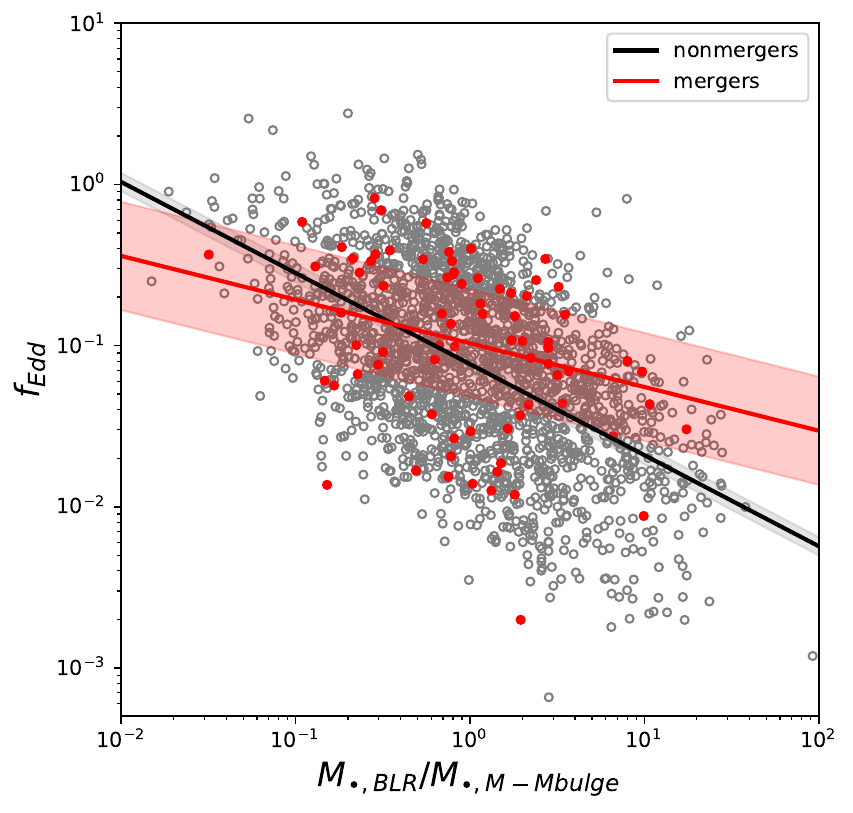} 
\end{center}
        \caption{Eddington ratio as a function of $M_{\bullet, BLR}/M_{\bullet, M-Mbulge}$, the ratio of the single-epoch virial SMBH mass from the BLR to the predicted SMBH mass from the $M_\bullet - M_{bulge}$ relation, for AGNs in nonmergers (top), AGNs in close galaxy pairs (middle), and a comparison of the two (bottom). The best-fit relations are shown as the solid lines, with scatter illustrated by the shaded regions. These relations are given in Equation~\ref{eq:fedd_nonmergers} and Equation~\ref{eq:fedd_mergers}. Undermassive SMBHs have $M_{\bullet, BLR}/M_{\bullet, M-Mbulge} < 1$, while overmassive SMBHs have $M_{\bullet, BLR}/M_{\bullet, M-Mbulge} >1$. In both mergers and nonmergers the Eddington ratio is highest for the most undermassive SMBHs (smallest $M_{\bullet, BLR}/M_{\bullet, M-Mbulge}$) and decreases towards the most overmassive SMBHs (largest $M_{\bullet, BLR}/M_{\bullet, M-Mbulge}$). The more undermassive a SMBH is, the faster it is growing in mass.}
        \label{fig:fedd_mbhratio}
\end{figure}

Next we consider the role of the Eddington ratio. We find a strong overall trend of decreasing Eddington ratio with increasing $M_{\bullet, BLR}/M_{\bullet, M-Mbulge}$ (Figure~\ref{fig:fedd_mbhratio}). We further subdivide the AGN population to examine whether there are different trends for AGNs in nonmergers as compared to AGNs in mergers. Specifically, we use a {\tt python} implementation of {\tt linmix} \citep{KE07.1}, which carries out Markov chain Monte Carlo simulations to perform a linear fit. For AGNs in nonmergers, we find a best-fit of
\begin{equation}
\label{eq:fedd_nonmergers}
    \log f_{Edd} = (-0.57 \pm 0.17) \log \left( \frac{M_{\bullet, BLR}}{M_{\bullet, M-Mbulge}} \right) -1.12^{+0.04}_{-0.05} \, ,
\end{equation}
with a scatter of 0.06.

Then, to fit the sample of AGNs in close galaxy pairs, we use {\tt linmix} with a weighted bootstrap resampling procedure to incorporate the probability that each pair will actually merge (Section~\ref{sample}). Final parameter estimates are then the median of the bootstrap distributions, while the uncertainties are estimated from the standard deviation of those distributions. For AGNs in close galaxy pairs, we find a best-fit of
\begin{equation}
\label{eq:fedd_mergers}
    \log f_{Edd} = (-0.27 \pm 0.40) \log \left( \frac{M_{\bullet, BLR}}{M_{\bullet, M-Mbulge}} \right) -(0.99 \pm 0.08) \, ,
\end{equation}
with a scatter of 0.34.

These two relations are shown in Figure~\ref{fig:fedd_mbhratio}. In both the merger and nonmerger populations, there is a steady decline from the highest Eddington ratios in the most undermassive SMBHs to the lowest Eddington ratios in the most overmassive SMBHs. Thus the Eddington ratios, on the whole, act to drive SMBHs toward the fiducial $M_\bullet - M_{bulge}$ relation. 

To assess whether differences in the two fitted relations could be driven by the smaller size of the merger sample,
we perform a sample-size-matched subsampling analysis. We draw 500 random subsets of the nonmerger sample, with each subset containing the same number of objects as the merger sample. For each realization, we then refit the relation using {\tt linmix}. We find a median slope of $-0.54$ with a $16-84\%$ range of $[-0.76, -0.31]$, a median intercept of $-1.10$ with a $16-84\%$ range of $[-1.18, -1.04]$, and a median scatter of $0.34$. Thus while the median scatter matches the scatter of the merger relation, the best-fit slope and intercept of the merger relation are not within the $16-84\%$ percentile range of the slope and intercept of the subsampled nonmerger relation. Thus, the merger and nonmerger relations do seem to be intrinsically different.

The best-fit relation for the merger sample has a higher intercept than the best-fit relation for the nonmerger sample, leading the best-fit merger relation to have higher Eddington ratios than the best-fit nonmerger relation for the majority of the AGNs (those with $M_{\bullet, BLR}/M_{\bullet, M-Mbulge} > 0.36$). This is consistent with our overall result that AGNs in mergers have higher Eddington ratios than AGNs in nonmergers (Section~\ref{mergers}). The majority (12/20) of the merger AGNs with $M_{\bullet, BLR}/M_{\bullet, M-Mbulge} < 0.36$ are in the primary galaxy of the merger, which we have shown have lower Eddington ratios overall than AGNs in the secondary galaxy (Section~\ref{primarysecondary}). This may help explain why the  best-fit merger relation has lower Eddington ratios than the best-fit nonmerger relation in this regime of $M_{\bullet, BLR}/M_{\bullet, M-Mbulge} < 0.36$.

\section{Median 22\% SMBH Mass Growth During Galaxy Mergers}
\label{smbh_mass_growth}

Next we use our data to probe the amount of SMBH mass growth that occurs during galaxy mergers. We transform our Eddington ratio measurements into fractional SMBH mass growth as follows. Assuming that a SMBH accretes at a constant rate $\dot{M}_\bullet$ over a timescale $\tau$, then the amount of SMBH mass growth over that timescale is $\Delta M_\bullet =\dot{M}_\bullet \, \tau$. Combining Equation~\ref{eq:lbol} and Equation~\ref{eq:mdot}, we find that the fractional mass growth $\Delta M_\bullet/M_\bullet$ of an accreting SMBH is
\begin{equation}
    \frac{\Delta M_\bullet}{M_\bullet} = \frac{4 \pi \, G \, m_p \, \tau}{\sigma_T \, \epsilon \, c} f_{Edd} = 2.22 \, f_{Edd} \;
    \label{eq:deltaMBH}
\end{equation}
where we have used the typical value of $\epsilon=0.1$ for SMBH accretion efficiency (e.g., \citealt{YU02.1}) and a timescale of $\tau=0.1$ Gyr. 

\begin{figure}[t]
\begin{center}
\includegraphics[width=\linewidth]{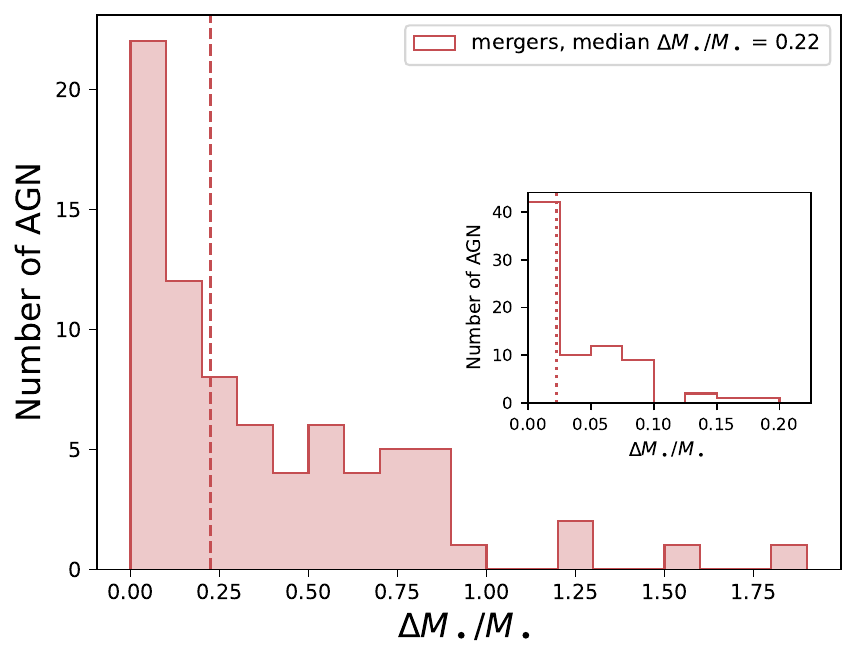} 
\end{center}
        \caption{Number of AGNs in mergers as a function of fractional SMBH mass growth. The median value (dashed vertical line) corresponds to 22\% mass growth for a SMBH during this single accretion episode lasting 0.1 Gyr. The inset shows the same histogram, but for an accretion timescale of $\tau = 10$ Myr instead (where the dotted line shows the median 2\% SMBH mass growth). We note that similar plots can be made for any of the merger subpopulations (Section~\ref{mergers}; Figure~\ref{fig:histograms} and Figure~\ref{fig:histograms_subsamples}) by multiplying the median $f_{Edd}$ values for the merger subpopulations by 2.22 (Equation~\ref{eq:mdot}) to determine the median $\Delta M_\bullet/M_\bullet$ values.}
        \label{fig:deltaM}
\end{figure}

The timescale is motivated by simulations of gas inflows during galaxy mergers, where the simulations find that merger-triggered SMBH accretion events persist for $\sim0.1$ Gyr \citep{DI05.1, HO05.1, VA12.1, CA15.1, YA19.1}. While each individual accretion burst may last $\sim 10^5$ yr \citep{KI15.3, SC15.1}, \cite{SC15.1} note that a merger-triggered accretion event can be made up of $\sim 1000$ of these short $\sim 10^5$ yr bursts (equaling a $\sim0.1$  Gyr accretion event in total). In this way, the AGN `flicker' timescale of $\sim 10^5$ yr is not in tension with our overall merger-triggered event timescale of $\sim0.1$ Gyr. We also note that the equation above can be easily scaled for different values of $\tau$; we do so in Figure~\ref{fig:deltaM} as an example. 

Figure~\ref{fig:deltaM} shows the distribution of fractional SMBH mass growth $\Delta M_\bullet/M_\bullet$ for the AGNs in galaxy mergers in our sample. The median $\Delta M_\bullet/M_\bullet$ for this sample is 0.22, corresponding to a median of 22\% SMBH mass growth. Similarly, any of the median $f_{Edd}$ values for merger subpopulations (Section~\ref{mergers}; Figure~\ref{fig:histograms} and Figure~\ref{fig:histograms_subsamples}) can be transformed into median $\Delta M_\bullet/M_\bullet$ values by multiplying by 2.22 (Equation~\ref{eq:mdot}). For example, the highest median $f_{Edd}$ value of a merger subsample (0.250, for undermassive SMBHs in minor mergers; Section~\ref{minorsecondary}) becomes a median $\Delta M_\bullet/M_\bullet = 0.56$, or a median of 56\% SMBH mass growth from a single accretion episode. 

We emphasize that the SMBH mass growth $\Delta M_\bullet/M_\bullet$ that we calculate is a for a single accretion event, and therefore a lower limit for the total amount of SMBH mass growth that occurs during the course of the galaxy merger. A galaxy merger can trigger multiple separate accretion events onto a SMBH (e.g., \citealt{VA12.1, CA15.1, YA19.1}), each building up the SMBH mass by a median value of $\Delta M_\bullet/M_\bullet=0.22$. Gas accretion onto the SMBH binary during the circumbinary gas disk phase can also build up the SMBH masses, as discussed in \citealt{CO25.1}.

\section{Relations between SMBH Mass Ratio and Galaxy Stellar Mass Ratio}
\label{qbh}

\subsection{\lowercase{$q}_{\bullet, BLR}$ Relations}
\label{qbh1}

To examine the effect of galaxy mergers on SMBH mass ratios, we now consider the relation between the SMBH mass ratio and the galaxy stellar mass ratio of the two galaxies in the pair. The SMBH mass ratio is
\begin{equation}
    q_\bullet = \frac{M_{\bullet, 2}} {M_{\bullet, 1}} \; ,
\end{equation}
where $M_{\bullet, 1}$ is the mass of the more massive SMBH in the pair, and $M_{\bullet, 2}$ is the mass of the less massive SMBH in the pair. With this definition, $q_\bullet$ is always $\leq 1$.

The galaxy stellar mass ratio is then
\begin{equation}
    q_{gal} = \frac{M_{*, 2}} {M_{*, 1}} \; ,
\end{equation}
where $M_{*, 1}$ is the mass of the more massive galaxy in the pair, and $M_{*, 2}$ is the mass of the less massive galaxy in the pair. With this definition, $q_{gal}$ is always $\leq 1$.

First, we fit a relation between $q_\bullet$ and $q_{gal}$ for the entire sample of SDSS close galaxy pairs at $0.02 \leq z \leq 0.2$ (Section~\ref{sample}). Our parent galaxy sample is mass complete to $M_* > 10^{8.9} M_\odot$ (Section~\ref{sample}), and here we  make an additional refinement for $q_{gal}$ completeness as well. We make a cut of $M_{*, 1} > 10^{9.5} \, M_\odot$ (which is equivalent to $M_{*, 1} > 4 \times 10^{8.9} \, M_\odot$) for the most massive galaxy in the pair, which enables us to create a sample that is complete over the galaxy stellar mass ratio range $0.25 < q_{gal} < 1$. Our resultant sample of 6,878 close galaxy pairs is then mass complete and $q_{gal}$ complete for $M_{*, 1} > 10^{9.5} \, M_\odot$ and $q_{gal} > 0.25$. 

\begin{figure}
\centering
\includegraphics[width=\linewidth]{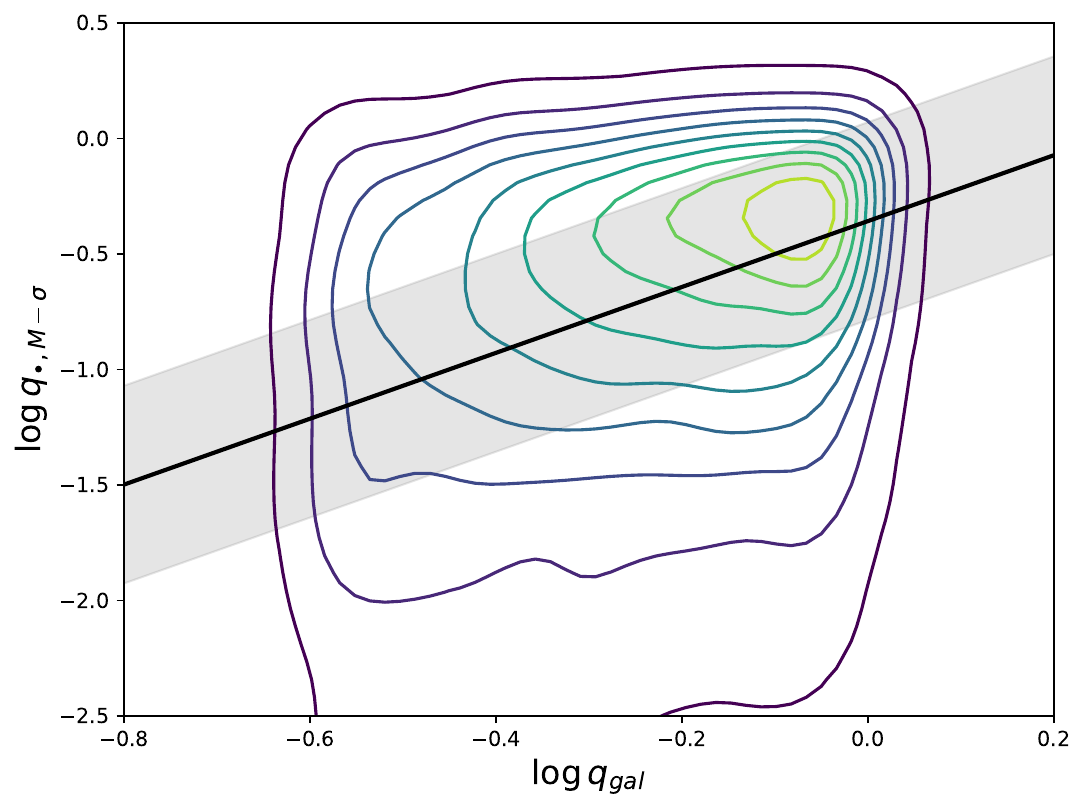}
\caption{The dependence of the SMBH mass ratio $q_{\bullet, M-\sigma}$ on the galaxy stellar mass ratio $q_{gal}$, for the galaxy stellar mass ($M_{*, 1} >10^{9.5} M_\odot$) complete and $q_{gal}$ ($>0.25$) complete sample of SDSS close galaxy pairs. Contours illustrate the close galaxy pair sample, where the mass of the SMBH each galaxy was derived from the stellar velocity dispersion using the $M_\bullet - \sigma$ relation \citep{DE19.1}. The colors of the contours are a visual aid to help distinguish different contour levels. The best-fit relation is shown as the black line, with the shaded regions illustrating the scatter. This relation is given in Table~\ref{tbl-1}.}
\label{fig:msigma_q}
\end{figure}

Then we estimate the mass of the SMBH in each galaxy from its stellar bulge velocity dispersion (Section~\ref{sample}), by applying the $M_\bullet - \sigma$ relation from \cite{DE19.1}. We use $M_\bullet - \sigma$ because it is the SMBH-galaxy scaling relation that has been shown to most accurately predict SMBH masses (e.g., \citealt{BE12.2,MA20.1,HU25.1,SH25.1}). This yields a SMBH mass ratio $q_{\bullet, M-\sigma}$ that is derived entirely from the $M_\bullet - \sigma$ relation. We use {\tt linmix} to fit the relation between $\log q_{\bullet, M-\sigma}$ and $\log q_{gal}$, and we carry out a weighted bootstrap resampling procedure to incorporate the probability that each pair will actually merge (Section~\ref{sample}). Final parameter estimates are the median of the bootstrap distributions, while we estimate the uncertainties from the standard deviation of those distributions. Our results are shown in Table~\ref{tbl-1} and Figure~\ref{fig:msigma_q}.

Next we consider only the subsample of galaxy close pairs where one of the galaxies hosts a broad-line AGN. After making the $M_{*, 1} > 10^{9.5} \, M_\odot$ and $q_{gal} > 0.25$ cuts (as also done above) to ensure a mass complete and $q_{gal}$ complete sample, our subsample consists of 57 galaxy close pairs where one galaxy in the pair hosts a broad-line AGN.

We define the initial SMBH mass ratio as 
\begin{equation}
    q_{\bullet, BLR, i} = \frac{M_{\bullet, BLR, i}} {M_{\bullet, comp, i}} \; ,
\end{equation}
where $M_{\bullet, BLR, i}$ is the single-epoch virial mass (\citealt{HU26.2}; Section~\ref{sample}) for the broad-line AGN in the galaxy pair and $M_{\bullet, comp, i}$ is the mass of the SMBH in the companion galaxy. Since the companion galaxy's SMBH does not have visible broad lines, we estimate that SMBH mass from the galaxy stellar bulge velocity dispersion and the $M_\bullet - \sigma$ relation from \cite{DE19.1}.

Then, with the assumption that the SMBH mass accretion rate continues for a timescale of 0.1 Gyr (Section~\ref{smbh_mass_growth}), we define the final SMBH mass ratio as
\begin{equation}
    q_{\bullet, BLR, f} = \frac{M_{\bullet, BLR, f}} {M_{\bullet, comp, f}} \; .
\end{equation}
Here, $M_{\bullet, BLR, f} = M_{\bullet, BLR, i} + \Delta M_{\bullet, BLR}$, with $\Delta M_{\bullet, BLR}$ defined by Equation~\ref{eq:deltaMBH}. Then $M_{\bullet, comp, f} = M_{\bullet, comp, i}$ for every galaxy in the sample except for the three systems that host a narrow-line AGN in the companion galaxy (Section~\ref{sample}). For those three AGNs, $M_{\bullet, comp, f} = M_{\bullet, comp, i}+ \Delta M_{\bullet, comp}$, where $\Delta M_{\bullet, comp} =\dot{M}_{\bullet, comp} \, \tau$ and $\dot{M}_{\bullet, comp} =  L_{bol, comp}/\epsilon c^2$. For $L_{bol, comp}$ we use the bolometric luminosity estimates for the narrow-line AGNs from Section~\ref{sample}, and we use $\epsilon = 0.1$ and $\tau=0.1$ Gyr as in Section~\ref{smbh_mass_growth}. 

\begin{figure}
\centering
\includegraphics[width=0.9\linewidth]{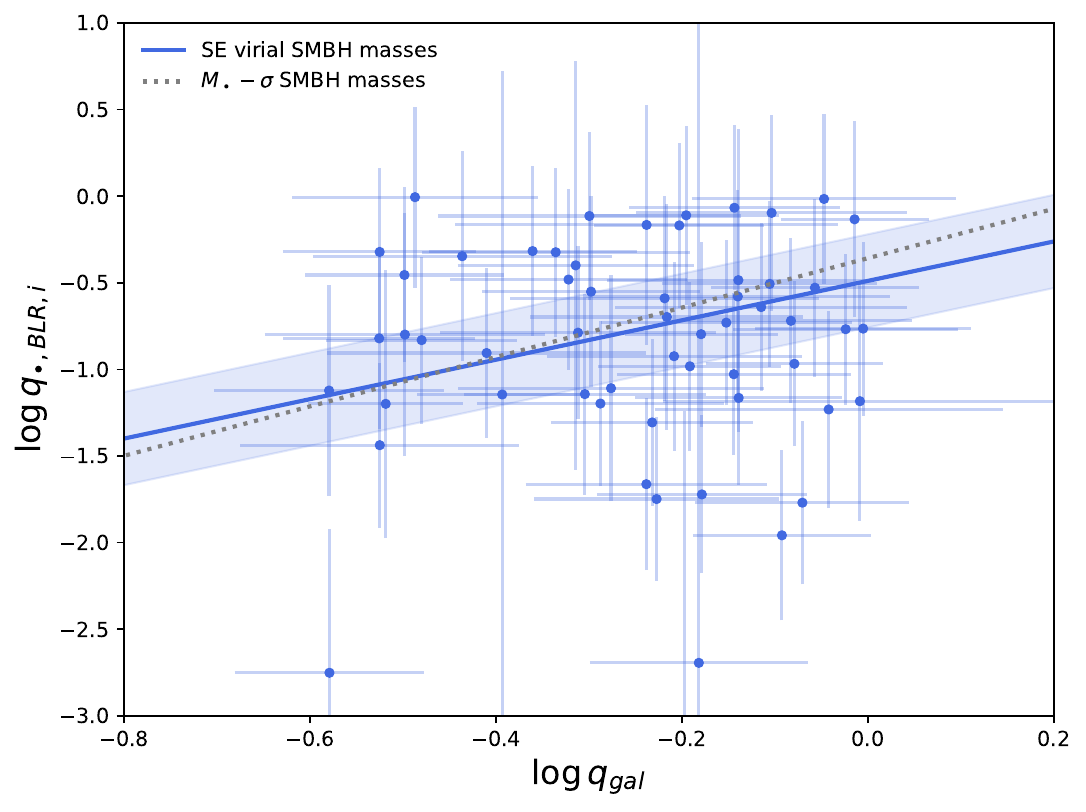}
\includegraphics[width=0.9\linewidth]{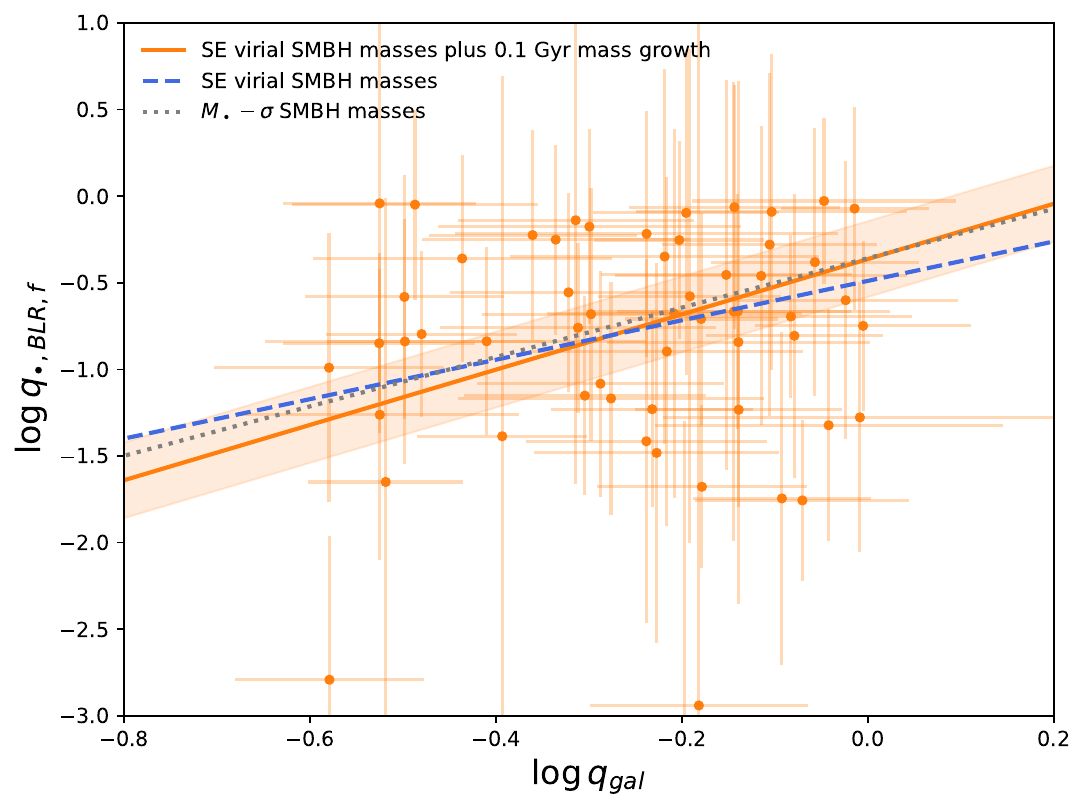}
\caption{The dependence of the SMBH mass ratio on the galaxy stellar mass ratio in close galaxy pairs where one galaxy hosts a broad-line AGN. {\bf Top}: $q_{\bullet, BLR, i}$, where the masses of the BL AGNs are from the single-epoch virial method and the masses of the SMBHs in the companion galaxies were derived using the $M_\bullet - \sigma$ relation \citep{DE19.1}. The best-fit relation is shown as the blue line, with the shaded regions illustrating the scatter. The $q_{\bullet, M-\sigma} - q_{gal}$ relation is shown as the dotted grey line for comparison.
{\bf Bottom}: $q_{\bullet, BLR, f}$, where the masses of the broad-line AGNs include estimated SMBH mass growth from a 0.1 Gyr accretion episode. The masses of the SMBHs in the companion galaxies are derived from $M_\bullet - \sigma$ when no narrow-line AGN is present, and include estimated SMBH mass growth from a 0.1 Gyr accretion episode for the three cases when a narrow-line AGN is present. The best-fit relation is shown as the orange line, with the shaded regions illustrating the scatter. For comparison, the  $q_{\bullet, M-\sigma} - q_{gal}$ relation is shown as the dotted grey line, while the $q_{\bullet, BLR, i} - q_{gal}$ relation is shown as the dashed blue line. These three relations are given in Table~\ref{tbl-1}.}
\label{fig:qfits1}
\end{figure}

To fit the relations between log $q_{\bullet, BLR, i}$ and log $q_{gal}$, and log $q_{\bullet, BLR, f}$ and log $q_{gal}$, we use the same {\tt linmix} procedure described above. Table~\ref{tbl-1} and Figure~\ref{fig:qfits1} show the results of these fits.

\begin{figure}
\centering
\includegraphics[width=\linewidth]{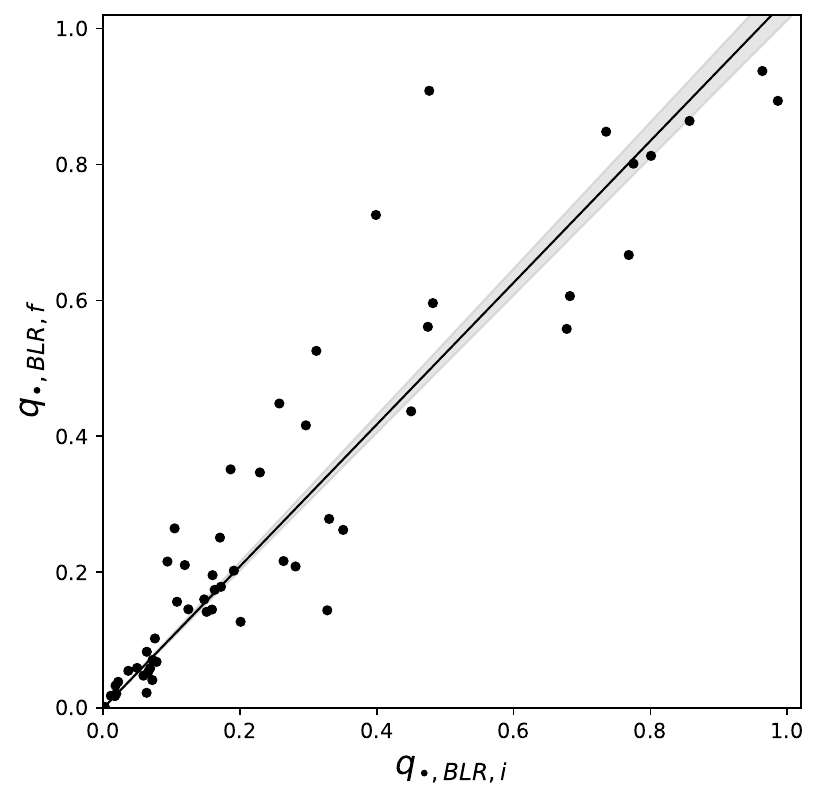}
\caption{SMBH mass ratios of close galaxy pairs (each hosting a BL AGN with a SMBH mass derived from the single-epoch virial method), before ($q_{\bullet, BLR, i}$) and after ($q_{\bullet, BLR, f}$) a 0.1 Gyr accretion episode of SMBH mass growth. The best-fit relation (Equation~\ref{eq:qfqi}) is shown in black, with shaded regions indicating the 68\% confidence interval.} 
\label{fig:qf_qi}
\end{figure}

For most of the sample, we find that using single-epoch virial SMBH masses instead of $M_\bullet - \sigma$ SMBH masses results in lower $q_\bullet$ values. 
Further, since AGNs in the secondary galaxy have higher accretion rates (Section~\ref{primarysecondary}), allowing a 0.1 Gyr episode of SMBH growth results in higher $q_\bullet$ on average (Figure~\ref{fig:qf_qi}). This explains why we find a larger intercept value (corresponding to larger overall $q_\bullet$ values)  for our fit to $q_{\bullet, BLR, f} - q_{gal}$ as compared to our fit to $q_{\bullet, BLR, i} - q_{gal}$. 

Our best-fit $q_{\bullet, BLR, i} - q_{gal}$ relation (Table~\ref{tbl-1}) is useful in that it provides an observationally-based estimate of the SMBH mass ratio of the SMBHs in a galaxy pair (or a sample of galaxy pairs) for which only $q_{gal}$ is known. If it is known that a galaxy pair hosts an AGN, then our best-fit $q_{\bullet, BLR, f} - q_{gal}$ relation provides an additional step of realism to the estimated SMBH mass ratio of the SMBH pair as they approach coalescence.

An orthogonal distance regression fit to $q_{\bullet, BLR, f}$ as a function of $q_{\bullet, BLR, i}$ and $q_{gal}$ shows no significant dependence on $q_{gal}$ (the best-fit coefficient is $0.0006 \pm 0.0016$ $q_{gal}$). The best fit to $q_{\bullet, BLR, f}$ as a function of $q_{\bullet, BLR, i}$ is then
\begin{equation}
    q_{\bullet, BLR, f} = (1.04 \pm 0.03) \,  q_{\bullet, BLR, i} \, ,
\label{eq:qfqi}
\end{equation}
which is shown in Figure~\ref{fig:qf_qi}.  We find that a 0.1 Gyr accretion event increases the SMBH mass ratio $q_{\bullet, BLR}$ by 4\%, on average.

\begin{deluxetable*}{cccccccc}
\tablecaption{Best fits to $\log_{10} q_\bullet = \alpha \log_{10} q_{gal} + \beta$}
\tablehead{\colhead{Sample} & \colhead{Method} & \colhead{$q_\bullet$} & \colhead{$M_{\bullet, \mathrm{BL \, AGN}}$} & \colhead{$M_{\bullet, \mathrm{comp}}$} & \colhead{$\alpha$} & \colhead{$\beta$} & \colhead{scatter}}   
\startdata
Galaxy & Based entirely on & $q_{\bullet, M-\sigma}$ & $M_{\bullet,M-\sigma}$ & $M_{\bullet, M-\sigma}$ & $1.426 \pm 0.062$ & $-0.358 \pm 0.018$ & $0.428$ \\
close pairs & $M_\bullet - \sigma$ & & & & & & \\
\hline
Galaxy close & SE virial mass & $q_{\bullet, BLR, i}$ & $M_{\bullet,BLR,i}$ & $M_{\bullet,M-\sigma}$ & $1.138 \pm 0.838$ & $-0.489 \pm 0.209$ & $0.269
$ \\
pairs with & for the & & & & & & \\
BL AGNs & BL AGNs & & & & & & \\
\hline
Galaxy close & Adding 0.1 Gyr & $q_{\bullet, BLR, f}$ & $M_{\bullet, BLR, i} + \Delta M_{\bullet, BLR}$ & $M_{\bullet,M-\sigma}+ \Delta M_{\bullet, comp}$ & $1.596 \pm 0.857$ & $-0.363 \pm 0.215$ & $0.219$ \\
pairs with & of SMBH & & & when NL AGN present; & & & \\
BL AGNs & mass growth & & & otherwise $M_{\bullet,M-\sigma}$ &  &  & 
\enddata
\tablecomments{Best fits to the relation between $q_\bullet = M_{\bullet, 2}/ M_{\bullet, 1}$ and $q_{gal}=M_{*, 2}/ M_{*, 1}$. The best-fit relations are illustrated in Figure~\ref{fig:msigma_q} and Figure~\ref{fig:qfits1}.}
\label{tbl-1} 
\end{deluxetable*}

\subsection{\lowercase{$q_{\bullet, \mathrm{\uppercase{BL \, AGN}}}$} Relations}
\label{qbh2}

While the previous subsection was agnostic to which galaxy in the pair hosted the broad-line AGN, in this subsection we track the broad-line AGN. Our results are useful for mapping the evolution of the SMBH mass ratio in cases in which it is known which galaxy in a pair hosts an AGN.

We begin by defining a SMBH mass ratio
\begin{equation}
    q_{\bullet, \mathrm{BL \, AGN}} = \frac{M_{\bullet, \mathrm{BL \, AGN}}}{M_{\bullet, \mathrm{comp}}} \; ,
\end{equation}
where we use the single-epoch virial mass for the mass of the broad-line AGN $M_{\bullet, \mathrm{BL \, AGN}}$ and the $M_\bullet - \sigma$ relation \citep{DE19.1} to derive the mass of the SMBH in the companion galaxy $M_{\bullet, \mathrm{comp}}$.

Then the corresponding galaxy stellar mass ratio is
\begin{equation}
    q_{gal, \mathrm{BL \, AGN}} = \frac{M_{*, \mathrm{BL \, AGN}}}{M_{*, \mathrm{comp}}} \; ,
\end{equation}
where $M_{*, \mathrm{BL \, AGN}}$ is the stellar mass of the galaxy hosting the broad-line AGN and $M_{*, \mathrm{comp}}$ is the stellar mass of the companion galaxy.

\begin{figure}
\centering
\includegraphics[width=0.9\linewidth]{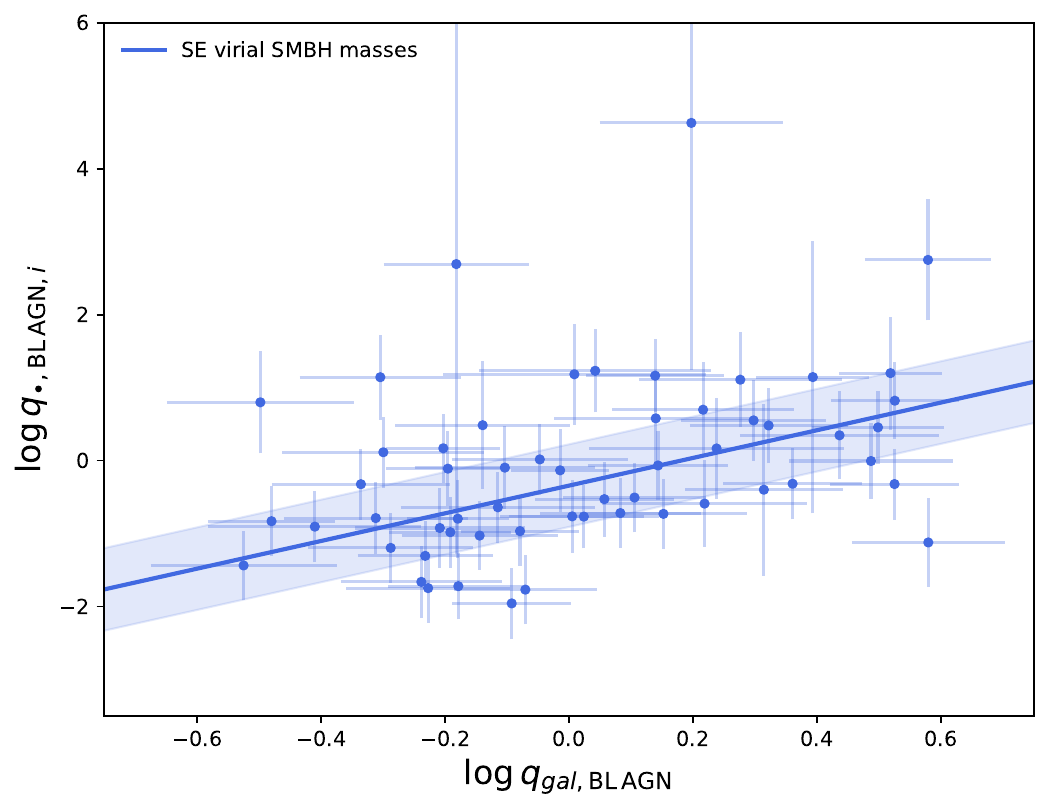}
\includegraphics[width=0.9\linewidth]{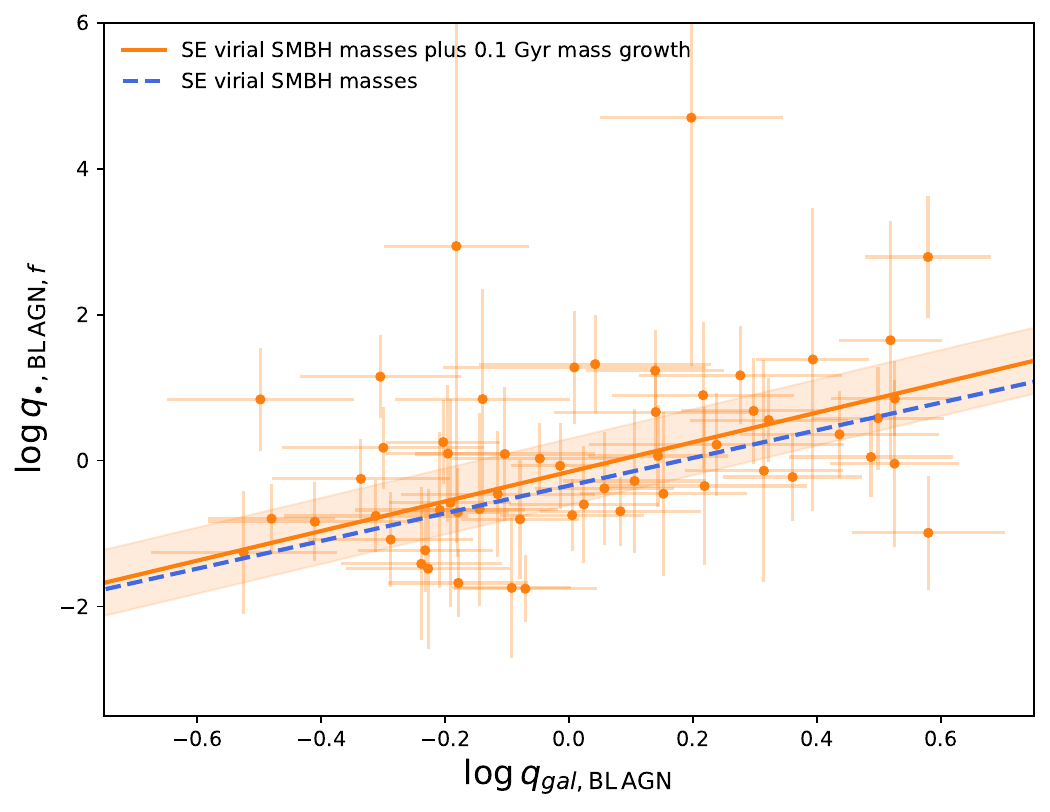}
\caption{The dependence of the SMBH mass ratio on the galaxy stellar mass ratio in close galaxy pairs, where the broad-line AGN is in the numerator of the mass ratios. {\bf Top}: $q_{\bullet, \mathrm{BL \, AGN}, i}$, where the masses of the BL AGNs are from the single-epoch virial method and the masses of the SMBHs in the companion galaxies $M_{\bullet, M-\sigma}$ were derived using the $M_\bullet - \sigma$ relation \citep{DE19.1}. The best-fit relation is shown as the blue line, with the shaded regions illustrating the scatter. 
{\bf Bottom}: $q_{\bullet, \mathrm{BL \, AGN}, f}$, where the masses of the broad-line AGNs include estimated SMBH mass growth from a 0.1 Gyr accretion episode. The masses of the SMBHs in the companion galaxies are derived from $M_\bullet - \sigma$ when no narrow-line AGN is present, and include estimated SMBH mass growth from a 0.1 Gyr accretion episode for the three cases when a narrow-line AGN is present. The best-fit relation is shown as the orange line, with the shaded regions illustrating the scatter and the best-fit $q_{\bullet, \mathrm{BL \, AGN}, i} - q_{gal, \mathrm{BL \, AGN}}$ relation is shown as the dashed blue line for comparison. These two relations are given in Table~\ref{tbl-2}.}
\label{fig:qfits2}
\end{figure}

Using the same procedure as in Section~\ref{qbh1}, we fit the relations between log $q_{\bullet, \mathrm{BL \, AGN}, i}$ and log $q_{gal, \mathrm{BL \, AGN}}$ and between log $q_{\bullet, \mathrm{BL \, AGN}, f}$ and log $q_{gal, \mathrm{BL \, AGN}}$ (where $q_{\bullet, \mathrm{BL \, AGN}, f}$ reflects the SMBH mass ratio after a 0.1 Gyr accretion episode; Section~\ref{qbh1}). Our results are shown in Table~\ref{tbl-2} and Figure~\ref{fig:qfits2}.

We find a best-fit relation between the initial SMBH mass ratio and final SMBH mass ratio (after 0.1 Gyr of accretion) of
\begin{equation}
    q_{\bullet, \mathrm{BL \, AGN}, f} = (1.23 \pm 0.03) \,  q_{\bullet, \mathrm{BL \, AGN}, i} \, ,
\end{equation}
which means that the 0.1 Gyr accretion event increases this version of the SMBH mass ratio, $q_{\bullet, \mathrm{BL \, AGN}}$, by 23\%, on average. 

\begin{deluxetable*}{cccccccc}
\tablecaption{Best fits to $\log_{10} q_{\bullet, \mathrm{BL \, AGN}} = A \log_{10} q_{gal, \mathrm{BL \, AGN}} + B$}
\tablehead{\colhead{Sample} & \colhead{Method} & \colhead{$q_{\bullet, \mathrm{BL \, AGN}}$} & \colhead{$M_{\bullet, \mathrm{BL \, AGN}}$} & \colhead{$M_{\bullet, \mathrm{comp}}$} & \colhead{$A$} & \colhead{$B$} & \colhead{scatter}}   
\startdata
Galaxy close & SE virial mass & $q_{\bullet, BLR, i}$ & $M_{\bullet, BLR,i}$ & $M_{\bullet, M-\sigma}$ & $1.898 \pm 0.494$ & $-0.343 \pm 0.103$ & $0.566$ \\
pairs with & for the & & & & & & \\
BL AGNs & BL AGNs & & & & & & \\
\hline
Galaxy close & Adding 0.1 Gyr & $q_{\bullet, BLR, f}$ & $M_{\bullet,BLR,i} + \Delta M_{\bullet, BLR}$ & $M_{\bullet, M-\sigma}+ \Delta M_{\bullet, comp}$ & $2.030 \pm 0.596$ & $-0.154 \pm 0.110$ & $0.453$ \\
pairs with & of SMBH & & & when NL AGN present; & & & \\
BL AGNs & mass growth & & & otherwise $M_{\bullet, M-\sigma}$ &  &  & 
\enddata
\tablecomments{Best fits to the relation between $q_{\bullet, \mathrm{BL \, AGN}} = M_{\bullet, \mathrm{BL \, AGN}} / M_{\bullet, \mathrm{comp}}$ and $q_{gal, \mathrm{BL \, AGN}} = M_{*, \mathrm{BL \, AGN}} / M_{*, \mathrm{comp}}$. The best-fit relations are illustrated in Figure~\ref{fig:qfits2}.}
\label{tbl-2} 
\end{deluxetable*} 

\section{Median SMBH Spin Increases to $\hat{\lowercase{a}}=0.56$ after Accretion during Galaxy Merger}
\label{spin}

Because the accreted gas has angular momentum, accretion also affects the spins of SMBHs. Since we do not know the spins of the SMBHs in our sample, for simplicity we assume that our SMBHs are non-rotating initially. Then we use the amount of SMBH mass growth from Equation~\ref{eq:deltaMBH} to calculate the influence of each accretion event on SMBH spin via the spin evolution equation \citep{BA70.1, VO05.3}. 

\begin{figure}[t]
\begin{center}
\includegraphics[width=\linewidth]{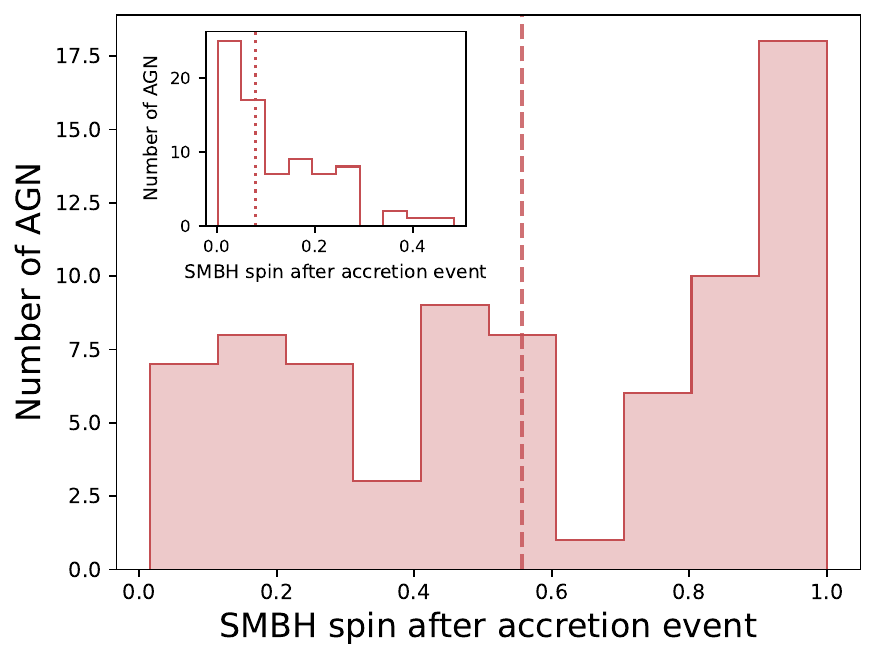} 
\end{center}
        \caption{Number of AGNs in mergers as a function of the dimensionless Kerr spin parameter ($\hat{a}$) after the SMBH has undergone an accretion event that grew the SMBH in mass by the amount given in Equation~\ref{eq:deltaMBH}. We assume the SMBHs are initially non-rotating, so that the spins would remain zero in the absence of any accretion. We find that the SMBHs increase their spins to a median value of 0.56  (dashed vertical line) during a single accretion episode lasting 0.1 Gyr. The inset shows the same histogram, but for an accretion timescale of $\tau = 10$ Myr instead (where the dotted line shows the median spin increase to 0.08).}
        \label{fig:spin}
\end{figure}

Our results are shown in Figure~\ref{fig:spin}. Whereas the SMBH spins would remain at zero for no accretion, with accretion we find that the dimensionless Kerr spin parameter increases to $\hat{a}=0.56$ for the median SMBH in our sample. For two SMBHs in our sample, we find that the SMBH mass growth is sufficient (a factor of $\sqrt{6}$; \citealt{VO05.3}) to spin them up to a maximally rotating state ($\hat{a}=1$). Overall the increased spins that we find have several implications, including for LISA waveform structures and gravitational wave recoil kick velocities, as described in Section~\ref{GWs}.

\section{Discussion}
\label{discussion}

\subsection{SMBH Accretion Rates Depend Strongly on the Under- or Overmassiveness of the SMBHs}
\label{underover}

Bringing all of our results together, the undermassiveness or overmassiveness of SMBHs relative to expectations from $M_\bullet - M_{bulge}$ has the largest effect on SMBH accretion rates. We find that undermassive SMBHs have high accretion rates, in both major and minor mergers. Our results show that galaxy mergers are an important avenue for building up undermassive SMBHs and moving them towards the fiducial $M_\bullet - M_{bulge}$ relation.

In contrast, we find that overmassive SMBHs have lower accretion rates and are in a phase of relatively slow SMBH mass growth. The SMBH masses remain relatively stable rather than further deviating from the $M_\bullet - M_{bulge}$ relation.

The galaxy stellar mass ratio also affects SMBH accretion rates during galaxy mergers. The stellar mass difference between the primary and secondary galaxies leads the primary galaxy to exert strong gravitational torques on the secondary galaxy, while the secondary galaxy exerts only weak gravitational torques on the primary galaxy. As a result, there are stronger gas inflows and therefore higher accretion rates onto the SMBH in the secondary galaxy than onto the SMBH in the primary galaxy. Indeed, we find that the undermassive SMBHs are more likely to be in secondary galaxies and are accreting at higher Eddington ratios (21/39 galaxies; median $\tilde{f}_{Edd} =0.26$) than undermassive SMBHs in primary galaxies (18/39 galaxies; median $\tilde{f}_{Edd} =0.16$). In contrast, overmassive SMBHs are more likely to be in primary galaxies (23/37 galaxies; median $\tilde{f}_{Edd} =0.08$) and have similar Eddington ratios to overmassive SMBHs in secondary galaxies (14/37 galaxies; median $\tilde{f}_{Edd} =0.08$).

Larger differences in primary and secondary galaxy stellar masses lead to larger discrepancies in the gravitational torques and accretion rates onto the SMBH in each, which is why we find that the accretion rates onto primary and secondary galaxies are the most disparate in minor mergers. This result is consistent with simulations, which also find that the mass ratio between the merging galaxies is the parameter that most affects the SMBH accretion rates \citep{CA15.1}. Minor galaxy mergers build up the mass of the secondary SMBH, driving the SMBH mass ratio closer to 1.

\subsection{SMBH Accretion During Galaxy Mergers Strengthens Gravitational Wave Signals and Increases Gravitational Wave Recoil Kick Velocities}
\label{GWs}

Further, our results directly imply stronger gravitational waves and shorter inspiral timescales for merging SMBHs. The chirp mass $\mathcal{M}$, which depends on the sum of the masses of the two SMBHs and their mass ratio $q_\bullet$, scales with the gravitational wave inspiral timescale as $\tau_{GW} \propto \mathcal{M}^{-5/3}$ and scales with the strain contribution from a SMBH binary as $h_s \propto \mathcal{M}^{5/3}$ (e.g., \citealt{TH87.1}).  The $\sim22\%$ SMBH mass growth (Section~\ref{fig:deltaM}) and the $q_\bullet$ increase (Section~\ref{qbh}) that we find both act to increase the chirp mass, which in turn shortens the inspiral timescales and increases the gravitational wave strain. 

In fact, our results show that SMBH mass growth during galaxy mergers is more than sufficient to explain the amplitude of the observed gravitational wave background detected by pulsar timing arrays. \cite{CO25.1} showed that adding just $\sim10\%$ SMBH mass growth during mergers to cosmological models of SMBH binaries amplifies the modeled gravitational wave background enough to match observations from pulsar timing arrays. Our results also imply a shorter time to the detection of the first continuous-wave source by pulsar timing arrays, due to the SMBH mass growth and corresponding stronger gravitational waves from a SMBH binary that is a continuous-wave source.

Our findings also imply that LISA will detect stronger gravitational waves from SMBH mergers than previously estimated. At the high redshifts that LISA is sensitive to (up to and beyond $z=20$), the available gas reservoirs and SMBH accretion rates are larger (e.g., \citealt{TA13.1,MA23.2}), resulting in even stronger gravitational waves from SMBH binaries than our low redshift ($z\sim0.1$) results show here. The increase in spin magnitudes that we find (Section~\ref{spin}) also means that LISA should observe stronger spin-dependent waveform structures and obtain more information about the gas accretion and alignment history of the merging black holes (e.g., \citealt{SA21.1, PR23.1}).

Another consequence of our results is that merged SMBHs will receive larger velocity kicks due to gravitational wave recoil. For spinning SMBHs, the kick velocity scales as $v_k \propto q_\bullet^2 / (1 + q_\bullet)^4$ (e.g., \citealt{LO11.2}). Based on our result that $q_\bullet$ increases after an accretion event (Section~\ref{qbh}), even one accretion episode during a galaxy merger leads to a higher velocity kick after the SMBHs coalesce. The increased spin magnitudes that we find (Section~\ref{spin}) also lead to higher recoil kick velocities on average (e.g., \citealt{VO07.2, BL16.1}). These velocity increases can make gravitational wave recoiling SMBHs easier to detect observationally, and expand the size of the population of wandering, off-nuclear SMBHs (e.g., \citealt{VO08.1, BL11.1, RI21.2}).

\subsection{SMBH Accretion During Galaxy Mergers Helps Build High Mass Black Holes
Observed by JWST at High Redshifts}

The enhanced gas supply and larger SMBH accretion rates at high redshifts, when combined with our results, could also help explain the surprisingly massive black holes found at high redshifts in JWST observations (e.g., \citealt{PA23.1, MA24.1}). Galaxy mergers not only combine the masses of the two SMBHs, but also trigger substantial additional SMBH mass growth via accretion events, as shown here.

\section{Conclusions}
\label{conclusions}

Galaxy mergers are known to drive gas onto SMBHs, but the effect has not been well quantified observationally. Here we carry out the first observational study of SMBH accretion rates, corresponding SMBH mass growth, and $q_\bullet$ evolution in galaxy mergers. We build our sample from a mass complete catalog of SDSS DR7 galaxies with total stellar mass $M_* > 10^{8.9} M_\odot$ and redshift $0.02 \leq z \leq 0.2$. We define a subsample of close galaxy pairs (via $\Delta v < 500\mathrm{\ km \ s}^{-1}$ and $5 < r_p\mathrm{\ (kpc)} < 100$) and crossmatch to a catalog of broad-line AGNs. This results in a sample of 2,300 broad-line AGNs, including 76 broad-line AGNs that are in close galaxy pairs. We use the broad lines to estimate SMBH masses via the single-epoch virial method, which is independent of SMBH-galaxy scaling relations. We then use the SMBH masses to measure the Eddington ratios of the broad-line AGNs as a probe of merger-triggered SMBH mass growth.

Our main results are summarized below.

1. Overall, AGNs in galaxy mergers have 1.2 times higher Eddington ratios than AGNs in nonmergers. Major mergers trigger 2.5 times higher Eddington ratios than minor mergers, the AGNs in secondary galaxies have 1.6 times higher Eddington ratios than the AGNs in primary galaxies, and SMBHs that are undermassive (relative to the predicted SMBH mass from $M_\bullet - M_{bulge}$) have 3.1 times higher Eddington ratios than the SMBHs that are overmassive. The largest Eddington ratios are found in undermassive SMBHs in minor mergers ($\tilde{f}_{Edd}=0.250$) and secondary galaxies in minor mergers ($\tilde{f}_{Edd}=0.205$; Figure~\ref{fig:histograms_subsamples}, Figure~\ref{fig:fexcess}).

2. For all galaxies (mergers and nonmergers), the Eddington ratio is highest for the most undermassive SMBHs (relative to the predicted SMBH mass from $M_\bullet - M_{bulge}$) and lowest for the most overmassive SMBHs (Figure~\ref{fig:fedd_mbhratio}). This trend in Eddington ratio drives undermassive SMBHs toward the fiducial $M_\bullet - M_{bulge}$ relation.

3. Assuming that the SMBH accretion rates that we measure continue for 0.1 Gyr, an accreting SMBH in a galaxy merger grows in SMBH mass by a median value of 22\% during this accretion episode (Figure~\ref{fig:deltaM}). This is a lower limit on the growth that SMBHs experience during galaxy mergers, as multiple accretion events can be triggered during the course of the galaxy merger (including during the circumbinary gas disk phase).

4. For most of our sample, at fixed galaxy stellar mass ratio the SMBH mass ratio $q_\bullet$ is lower when using single-epoch virial SMBH masses than when using SMBH masses derived from $M_\bullet - \sigma$ (Table~\ref{tbl-1}, Figure~\ref{fig:qfits1}).

5. A 0.1 Gyr accretion episode during a galaxy merger tends to drive SMBH mass ratios higher, making major SMBH mergers more major. A 0.1 Gyr accretion episode increases the typical SMBH mass ratio by 4\%, independent of the mass ratio of the galaxy pair hosting the SMBHs (Figure~\ref{fig:qf_qi}).

6. If we assume that the SMBHs in our sample are initially non-rotating, then the amount of SMBH mass growth that we find during galaxy mergers implies that the spins increase to a median dimensionless Kerr spin parameter of $\hat{a}=0.56$. Two of the SMBHs are spun up to a maxmially rotating state of $\hat{a}=1$.

7. Our results imply stronger gravitational waves and shorter gravitational wave inspiral timescales for SMBH binaries detectable by pulsar timing arrays and by LISA. Further, when the SMBHs coalesce, the resultant SMBH will receive a larger velocity kick due to gravitational wave recoil. Our work also helps explain the very massive black holes found at high redshifts by JWST.

Our results here, particularly the relations we fit between SMBH mass ratio and host galaxy stellar mass ratio (Table~\ref{tbl-1} and Table~\ref{tbl-2}), are vital for building more realistic, observationally-driven models of SMBH pair evolution during galaxy mergers. Such accurate models are essential for explaining the buildup of SMBH mass over time and the gravitational waves that are produced by coalescing SMBHs.

\acknowledgements We thank the anonymous referee for comments that have improved the content and clarity of this paper. J.M.C. and M.C.H. acknowledge support from NSF AST-1847938 and NSF AST-2510894. J.M.C. recognizes a College Scholar Award from the University of Colorado, Boulder, which was made possible through the generosity of donors to the College of Arts and Sciences.

\bibliographystyle{aasjournalv7}

\begin{thebibliography}{}
\expandafter\ifx\csname natexlab\endcsname\relax\def\natexlab#1{#1}\fi
\providecommand{\url}[1]{\href{#1}{#1}}
\providecommand{\dodoi}[1]{doi:~\href{http://doi.org/#1}{\nolinkurl{#1}}}
\providecommand{\doeprint}[1]{\href{http://ascl.net/#1}{\nolinkurl{http://ascl.net/#1}}}
\providecommand{\doarXiv}[1]{\href{https://arxiv.org/abs/#1}{\nolinkurl{https://arxiv.org/abs/#1}}}

% type= article
\bibitem[{K.~N. {Abazajian} {et~al.}(2009){Abazajian}, {Adelman-McCarthy},
  {Ag{\"u}eros}, {Allam}, {Allende Prieto}, {An}, {Anderson}, {Anderson},
  {Annis}, {Bahcall}, {Bailer-Jones}, {Barentine}, {Bassett}, {Becker},
  {Beers}, {Bell}, {Belokurov}, {Berlind}, {Berman}, {Bernardi}, {Bickerton},
  {Bizyaev}, {Blakeslee}, {Blanton}, {Bochanski}, {Boroski}, {Brewington},
  {Brinchmann}, {Brinkmann}, {Brunner}, {Budav{\'a}ri}, {Carey}, {Carliles},
  {Carr}, {Castander}, {Cinabro}, {Connolly}, {Csabai}, {Cunha}, {Czarapata},
  {Davenport}, {de Haas}, {Dilday}, {Doi}, {Eisenstein}, {Evans}, {Evans},
  {Fan}, {Friedman}, {Frieman}, {Fukugita}, {G{\"a}nsicke}, {Gates},
  {Gillespie}, {Gilmore}, {Gonzalez}, {Gonzalez}, {Grebel}, {Gunn},
  {Gy{\"o}ry}, {Hall}, {Harding}, {Harris}, {Harvanek}, {Hawley}, {Hayes},
  {Heckman}, {Hendry}, {Hennessy}, {Hindsley}, {Hoblitt}, {Hogan}, {Hogg},
  {Holtzman}, {Hyde}, {Ichikawa}, {Ichikawa}, {Im}, {Ivezi{\'c}}, {Jester},
  {Jiang}, {Johnson}, {Jorgensen}, {Juri{\'c}}, {Kent}, {Kessler}, {Kleinman},
  {Knapp}, {Konishi}, {Kron}, {Krzesinski}, {Kuropatkin}, {Lampeitl},
  {Lebedeva}, {Lee}, {Lee}, {French Leger}, {L{\'e}pine}, {Li}, {Lima}, {Lin},
  {Long}, {Loomis}, {Loveday}, {Lupton}, {Magnier}, {Malanushenko},
  {Malanushenko}, {Mandelbaum}, {Margon}, {Marriner}, {Mart{\'\i}nez-Delgado},
  {Matsubara}, {McGehee}, {McKay}, {Meiksin}, {Morrison}, {Mullally}, {Munn},
  {Murphy}, {Nash}, {Nebot}, {Neilsen}, {Newberg}, {Newman}, {Nichol},
  {Nicinski}, {Nieto-Santisteban}, {Nitta}, {Okamura}, {Oravetz}, {Ostriker},
  {Owen}, {Padmanabhan}, {Pan}, {Park}, {Pauls}, {Peoples}, {Percival}, {Pier},
  {Pope}, {Pourbaix}, {Price}, {Purger}, {Quinn}, {Raddick}, {Re Fiorentin},
  {Richards}, {Richmond}, {Riess}, {Rix}, {Rockosi}, {Sako}, {Schlegel},
  {Schneider}, {Scholz}, {Schreiber}, {Schwope}, {Seljak}, {Sesar}, {Sheldon},
  {Shimasaku}, {Sibley}, {Simmons}, {Sivarani}, {Allyn Smith}, {Smith},
  {Smol{\v{c}}i{\'c}}, {Snedden}, {Stebbins}, {Steinmetz}, {Stoughton},
  {Strauss}, {SubbaRao}, {Suto}, {Szalay}, {Szapudi}, {Szkody}, {Tanaka},
  {Tegmark}, {Teodoro}, {Thakar}, {Tremonti}, {Tucker}, {Uomoto}, {Vanden
  Berk}, {Vandenberg}, {Vidrih}, {Vogeley}, {Voges}, {Vogt}, {Wadadekar},
  {Watters}, {Weinberg}, {West}, {White}, {Wilhite}, {Wonders}, {Yanny},
  {Yocum}, {York}, {Zehavi}, {Zibetti}, \& {Zucker}}]{AB09.1}
{Abazajian}, K.~N., {Adelman-McCarthy}, J.~K., {Ag{\"u}eros}, M.~A., {et~al.}
  2009, \bibinfo{title}{{The Seventh Data Release of the Sloan Digital Sky
  Survey},} \apjs, 182, 543

% type= article
\bibitem[{G. {Agazie} {et~al.}(2023{\natexlab{a}}){Agazie}, {Anumarlapudi},
  {Archibald}, {Arzoumanian}, {Baker}, {B{\'e}csy}, {Blecha}, {Brazier},
  {Brook}, {Burke-Spolaor}, {Burnette}, {Case}, {Charisi}, {Chatterjee},
  {Chatziioannou}, {Cheeseboro}, {Chen}, {Cohen}, {Cordes}, {Cornish},
  {Crawford}, {Cromartie}, {Crowter}, {Cutler}, {Decesar}, {Degan}, {Demorest},
  {Deng}, {Dolch}, {Drachler}, {Ellis}, {Ferrara}, {Fiore}, {Fonseca},
  {Freedman}, {Garver-Daniels}, {Gentile}, {Gersbach}, {Glaser}, {Good},
  {G{\"u}ltekin}, {Hazboun}, {Hourihane}, {Islo}, {Jennings}, {Johnson},
  {Jones}, {Kaiser}, {Kaplan}, {Kelley}, {Kerr}, {Key}, {Klein}, {Laal}, {Lam},
  {Lamb}, {Lazio}, {Lewandowska}, {Littenberg}, {Liu}, {Lommen}, {Lorimer},
  {Luo}, {Lynch}, {Ma}, {Madison}, {Mattson}, {McEwen}, {McKee}, {McLaughlin},
  {McMann}, {Meyers}, {Meyers}, {Mingarelli}, {Mitridate}, {Natarajan}, {Ng},
  {Nice}, {Ocker}, {Olum}, {Pennucci}, {Perera}, {Petrov}, {Pol}, {Radovan},
  {Ransom}, {Ray}, {Romano}, {Sardesai}, {Schmiedekamp}, {Schmiedekamp},
  {Schmitz}, {Schult}, {Shapiro-Albert}, {Siemens}, {Simon}, {Siwek}, {Stairs},
  {Stinebring}, {Stovall}, {Sun}, {Susobhanan}, {Swiggum}, {Taylor}, {Taylor},
  {Turner}, {Unal}, {Vallisneri}, {van Haasteren}, {Vigeland}, {Wahl}, {Wang},
  {Witt}, {Young}, \& {Nanograv Collaboration}}]{AG23.1}
{Agazie}, G., {Anumarlapudi}, A., {Archibald}, A.~M., {et~al.}
  2023{\natexlab{a}}, \bibinfo{title}{{The NANOGrav 15 yr Data Set: Evidence
  for a Gravitational-wave Background},} \apjl, 951, L8

% type= article
\bibitem[{G. {Agazie} {et~al.}(2023{\natexlab{b}}){Agazie}, {Anumarlapudi},
  {Archibald}, {Baker}, {B{\'e}csy}, {Blecha}, {Bonilla}, {Brazier}, {Brook},
  {Burke-Spolaor}, {Burnette}, {Case}, {Casey-Clyde}, {Charisi}, {Chatterjee},
  {Chatziioannou}, {Cheeseboro}, {Chen}, {Cohen}, {Cordes}, {Cornish},
  {Crawford}, {Cromartie}, {Crowter}, {Cutler}, {D'Orazio}, {Decesar}, {Degan},
  {Demorest}, {Deng}, {Dolch}, {Drachler}, {Ferrara}, {Fiore}, {Fonseca},
  {Freedman}, {Gardiner}, {Garver-Daniels}, {Gentile}, {Gersbach}, {Glaser},
  {Good}, {G{\"u}ltekin}, {Hazboun}, {Hourihane}, {Islo}, {Jennings},
  {Johnson}, {Jones}, {Kaiser}, {Kaplan}, {Kelley}, {Kerr}, {Key}, {Laal},
  {Lam}, {Lamb}, {Lazio}, {Lewandowska}, {Littenberg}, {Liu}, {Luo}, {Lynch},
  {Ma}, {Madison}, {McEwen}, {McKee}, {McLaughlin}, {McMann}, {Meyers},
  {Meyers}, {Mingarelli}, {Mitridate}, {Natarajan}, {Ng}, {Nice}, {Ocker},
  {Olum}, {Pennucci}, {Perera}, {Petrov}, {Pol}, {Radovan}, {Ransom}, {Ray},
  {Romano}, {Runnoe}, {Sardesai}, {Schmiedekamp}, {Schmiedekamp}, {Schmitz},
  {Schult}, {Shapiro-Albert}, {Siemens}, {Simon}, {Siwek}, {Stairs},
  {Stinebring}, {Stovall}, {Sun}, {Susobhanan}, {Swiggum}, {Taylor}, {Taylor},
  {Turner}, {Unal}, {Vallisneri}, {Vigeland}, {Wachter}, {Wahl}, {Wang},
  {Witt}, {Wright}, {Young}, \& {Nanograv Collaboration}}]{AG23.2}
{Agazie}, G., {Anumarlapudi}, A., {Archibald}, A.~M., {et~al.}
  2023{\natexlab{b}}, \bibinfo{title}{{The NANOGrav 15 yr Data Set: Constraints
  on Supermassive Black Hole Binaries from the Gravitational-wave Background},}
  \apjl, 952, L37

% type= article
\bibitem[{P. {Amaro-Seoane} {et~al.}(2017){Amaro-Seoane}, {Audley}, {Babak},
  {Baker}, {Barausse}, {Bender}, {Berti}, {Binetruy}, {Born}, {Bortoluzzi},
  {Camp}, {Caprini}, {Cardoso}, {Colpi}, {Conklin}, {Cornish}, {Cutler},
  {Danzmann}, {Dolesi}, {Ferraioli}, {Ferroni}, {Fitzsimons}, {Gair}, {Gesa
  Bote}, {Giardini}, {Gibert}, {Grimani}, {Halloin}, {Heinzel}, {Hertog},
  {Hewitson}, {Holley-Bockelmann}, {Hollington}, {Hueller}, {Inchauspe},
  {Jetzer}, {Karnesis}, {Killow}, {Klein}, {Klipstein}, {Korsakova}, {Larson},
  {Livas}, {Lloro}, {Man}, {Mance}, {Martino}, {Mateos}, {McKenzie},
  {McWilliams}, {Miller}, {Mueller}, {Nardini}, {Nelemans}, {Nofrarias},
  {Petiteau}, {Pivato}, {Plagnol}, {Porter}, {Reiche}, {Robertson},
  {Robertson}, {Rossi}, {Russano}, {Schutz}, {Sesana}, {Shoemaker}, {Slutsky},
  {Sopuerta}, {Sumner}, {Tamanini}, {Thorpe}, {Troebs}, {Vallisneri},
  {Vecchio}, {Vetrugno}, {Vitale}, {Volonteri}, {Wanner}, {Ward}, {Wass},
  {Weber}, {Ziemer}, \& {Zweifel}}]{AM17.1}
{Amaro-Seoane}, P., {Audley}, H., {Babak}, S., {et~al.} 2017,
  \bibinfo{title}{{Laser Interferometer Space Antenna},} arXiv e-prints,
  arXiv:1702.00786

% type= article
\bibitem[{J.~M. {Bardeen}(1970){Bardeen}}]{BA70.1}
{Bardeen}, J.~M. 1970, \bibinfo{title}{{Kerr Metric Black Holes},} \nat, 226,
  64

% type= article
\bibitem[{R.~S. {Barrows} {et~al.}(2017){Barrows}, {Comerford}, {Greene}, \&
  {Pooley}}]{BA17.1}
{Barrows}, R.~S., {Comerford}, J.~M., {Greene}, J.~E., \& {Pooley}, D. 2017,
  \bibinfo{title}{{Spatially Offset Active Galactic Nuclei. II. Triggering in
  Galaxy Mergers},} \apj, 838, 129

% type= article
\bibitem[{R.~S. {Barrows} {et~al.}(2023){Barrows}, {Comerford}, {Stern}, \&
  {Assef}}]{BA23.1}
{Barrows}, R.~S., {Comerford}, J.~M., {Stern}, D., \& {Assef}, R.~J. 2023,
  \bibinfo{title}{{A Census of WISE-selected Dual and Offset AGNs Across the
  Sky: New Constraints on Merger-driven Triggering of Obscured AGNs},} \apj,
  951, 92

% type= article
\bibitem[{A. {Beifiori} {et~al.}(2012){Beifiori}, {Courteau}, {Corsini}, \&
  {Zhu}}]{BE12.2}
{Beifiori}, A., {Courteau}, S., {Corsini}, E.~M., \& {Zhu}, Y. 2012,
  \bibinfo{title}{{On the correlations between galaxy properties and
  supermassive black hole mass},} \mnras, 419, 2497

% type= article
\bibitem[{J.~D. {Bekenstein}(1973){Bekenstein}}]{BE73.1}
{Bekenstein}, J.~D. 1973 \apj, 183, 657

% type= article
\bibitem[{R. {Bezanson} {et~al.}(2011){Bezanson}, {van Dokkum}, {Franx},
  {Brammer}, {Brinchmann}, {Kriek}, {Labb{\'e}}, {Quadri}, {Rix}, {van de
  Sande}, {Whitaker}, \& {Williams}}]{BE11.2}
{Bezanson}, R., {van Dokkum}, P.~G., {Franx}, M., {et~al.} 2011,
  \bibinfo{title}{{Redshift Evolution of the Galaxy Velocity Dispersion
  Function},} \apjl, 737, L31

% type= article
\bibitem[{A.~K. {Bhowmick} {et~al.}(2025){Bhowmick}, {Blecha}, {Kelley},
  {Sivasankaran}, {Torrey}, {Weinberger}, {Chen}, {Vogelsberger}, {Hernquist},
  \& {Natarajan}}]{BH25.1}
{Bhowmick}, A.~K., {Blecha}, L., {Kelley}, L.~Z., {et~al.} 2025,
  \bibinfo{title}{{Dynamics of low-mass black hole seeds in the BRAHMA
  simulations using subgrid-dynamical friction: Impact on merger-driven black
  hole growth in the high redshift Universe},} arXiv e-prints,
  arXiv:2506.09184

% type= article
\bibitem[{L. {Blecha} {et~al.}(2011){Blecha}, {Cox}, {Loeb}, \&
  {Hernquist}}]{BL11.1}
{Blecha}, L., {Cox}, T.~J., {Loeb}, A., \& {Hernquist}, L. 2011,
  \bibinfo{title}{{Recoiling black holes in merging galaxies: relationship to
  active galactic nucleus lifetimes, starbursts and the
  M$_{BH}$-{\ensuremath{\sigma}}$_{*}$ relation},} \mnras, 412, 2154

% type= article
\bibitem[{L. {Blecha} \& A. {Loeb}(2008){Blecha} \& {Loeb}}]{BL08.1}
{Blecha}, L., \& {Loeb}, A. 2008, \bibinfo{title}{{Effects of
  gravitational-wave recoil on the dynamics and growth of supermassive black
  holes},} \mnras, 390, 1311

% type= article
\bibitem[{L. {Blecha} {et~al.}(2013){Blecha}, {Loeb}, \& {Narayan}}]{BL13.1}
{Blecha}, L., {Loeb}, A., \& {Narayan}, R. 2013, \bibinfo{title}{{Double-peaked
  narrow-line signatures of dual supermassive black holes in galaxy merger
  simulations},} \mnras, 429, 2594

% type= article
\bibitem[{L. {Blecha} {et~al.}(2016){Blecha}, {Sijacki}, {Kelley}, {Torrey},
  {Vogelsberger}, {Nelson}, {Springel}, {Snyder}, \& {Hernquist}}]{BL16.1}
{Blecha}, L., {Sijacki}, D., {Kelley}, L.~Z., {et~al.} 2016,
  \bibinfo{title}{{Recoiling black holes: prospects for detection and
  implications of spin alignment},} \mnras, 456, 961

% type= article
\bibitem[{T. {Caglar} {et~al.}(2023){Caglar}, {Koss}, {Burtscher},
  {Trakhtenbrot}, {Erdim}, {Mej{\'\i}a-Restrepo}, {Ricci}, {Powell}, {Ricci},
  {Mushotzky}, {Bauer}, {Ananna}, {B{\"a}r}, {Brandl}, {Brinchmann},
  {Harrison}, {Ichikawa}, {Kakkad}, {Oh}, {Riffel}, {Sartori}, {Smith},
  {Stern}, \& {Urry}}]{CA23.1}
{Caglar}, T., {Koss}, M.~J., {Burtscher}, L., {et~al.} 2023,
  \bibinfo{title}{{BASS. XXXV. The M $_{BH}$-{\ensuremath{\sigma}}* Relation of
  105 Month Swift-BAT Type 1 AGNs},} \apj, 956, 60

% type= article
\bibitem[{S. {Callegari} {et~al.}(2011){Callegari}, {Kazantzidis}, {Mayer},
  {Colpi}, {Bellovary}, {Quinn}, \& {Wadsley}}]{CA11.1}
{Callegari}, S., {Kazantzidis}, S., {Mayer}, L., {et~al.} 2011,
  \bibinfo{title}{{Growing Massive Black Hole Pairs in Minor Mergers of Disk
  Galaxies},} \apj, 729, 85

% type= article
\bibitem[{P.~R. {Capelo} {et~al.}(2015){Capelo}, {Volonteri}, {Dotti},
  {Bellovary}, {Mayer}, \& {Governato}}]{CA15.1}
{Capelo}, P.~R., {Volonteri}, M., {Dotti}, M., {et~al.} 2015,
  \bibinfo{title}{{Growth and activity of black holes in galaxy mergers with
  varying mass ratios},} \mnras, 447, 2123

% type= article
\bibitem[{B. {Catinella} {et~al.}(2018){Catinella}, {Saintonge}, {Janowiecki},
  {Cortese}, {Dav{\'e}}, {Lemonias}, {Cooper}, {Schiminovich}, {Hummels},
  {Fabello}, {Ger{\'e}b}, {Kilborn}, \& {Wang}}]{CA18.1}
{Catinella}, B., {Saintonge}, A., {Janowiecki}, S., {et~al.} 2018,
  \bibinfo{title}{{xGASS: total cold gas scaling relations and
  molecular-to-atomic gas ratios of galaxies in the local Universe},} \mnras,
  476, 875

% type= article
\bibitem[{O. {{\c{C}}atmabacak} {et~al.}(2022){{\c{C}}atmabacak}, {Feldmann},
  {Angl{\'e}s-Alc{\'a}zar}, {Faucher-Gigu{\`e}re}, {Hopkins}, \&
  {Kere{\v{s}}}}]{CA22.2}
{{\c{C}}atmabacak}, O., {Feldmann}, R., {Angl{\'e}s-Alc{\'a}zar}, D., {et~al.}
  2022, \bibinfo{title}{{Black hole-galaxy scaling relations in FIRE: the
  importance of black hole location and mergers},} \mnras, 511, 506

% type= article
\bibitem[{J.~M. {Comerford} {et~al.}(2015){Comerford}, {Pooley}, {Barrows},
  {Greene}, {Zakamska}, {Madejski}, \& {Cooper}}]{CO15.1}
{Comerford}, J.~M., {Pooley}, D., {Barrows}, R.~S., {et~al.} 2015,
  \bibinfo{title}{{Merger-driven Fueling of Active Galactic Nuclei: Six Dual
  and Offset AGNs Discovered with Chandra and Hubble Space Telescope
  Observations},} \apj, 806, 219

% type= article
\bibitem[{J.~M. {Comerford} \& J. {Simon}(2025){Comerford} \& {Simon}}]{CO25.1}
{Comerford}, J.~M., \& {Simon}, J. 2025, \bibinfo{title}{{Preferential
  Accretion onto the Secondary Black Hole Strengthens Gravitational-wave
  Signals},} \apj, 994, 168

% type= article
\bibitem[{S. {de Nicola} {et~al.}(2019){de Nicola}, {Marconi}, \&
  {Longo}}]{DE19.1}
{de Nicola}, S., {Marconi}, A., \& {Longo}, G. 2019, \bibinfo{title}{{The
  fundamental relation between supermassive black holes and their host
  galaxies},} \mnras, 490, 600

% type= article
\bibitem[{T. {Di Matteo} {et~al.}(2005){Di Matteo}, {Springel}, \&
  {Hernquist}}]{DI05.1}
{Di Matteo}, T., {Springel}, V., \& {Hernquist}, L. 2005,
  \bibinfo{title}{{Energy input from quasars regulates the growth and activity
  of black holes and their host galaxies},} \nat, 433, 604

% type= article
\bibitem[{S.~L. {Ellison} {et~al.}(2013){Ellison}, {Mendel}, {Patton}, \&
  {Scudder}}]{EL13.1}
{Ellison}, S.~L., {Mendel}, J.~T., {Patton}, D.~R., \& {Scudder}, J.~M. 2013,
  \bibinfo{title}{{Galaxy pairs in the Sloan Digital Sky Survey - VIII. The
  observational properties of post-merger galaxies},} \mnras, 435, 3627

% type= article
\bibitem[{ {EPTA Collaboration} {et~al.}(2023){EPTA Collaboration}, {InPTA
  Collaboration}, {Antoniadis}, {Arumugam}, {Arumugam}, {Babak}, {Bagchi}, {Bak
  Nielsen}, {Bassa}, {Bathula}, {Berthereau}, {Bonetti}, {Bortolas}, {Brook},
  {Burgay}, {Caballero}, {Chalumeau}, {Champion}, {Chanlaridis}, {Chen},
  {Cognard}, {Dandapat}, {Deb}, {Desai}, {Desvignes}, {Dhanda-Batra},
  {Dwivedi}, {Falxa}, {Ferdman}, {Franchini}, {Gair}, {Goncharov}, {Gopakumar},
  {Graikou}, {Grie{\ss}meier}, {Guillemot}, {Guo}, {Gupta}, {Hisano}, {Hu},
  {Iraci}, {Izquierdo-Villalba}, {Jang}, {Jawor}, {Janssen}, {Jessner},
  {Joshi}, {Kareem}, {Karuppusamy}, {Keane}, {Keith}, {Kharbanda}, {Kikunaga},
  {Kolhe}, {Kramer}, {Krishnakumar}, {Lackeos}, {Lee}, {Liu}, {Liu}, {Lyne},
  {McKee}, {Maan}, {Main}, {Mickaliger}, {Ni{\c{t}}u}, {Nobleson}, {Paladi},
  {Parthasarathy}, {Perera}, {Perrodin}, {Petiteau}, {Porayko}, {Possenti},
  {Prabu}, {Quelquejay Leclere}, {Rana}, {Samajdar}, {Sanidas}, {Sesana},
  {Shaifullah}, {Singha}, {Speri}, {Spiewak}, {Srivastava}, {Stappers},
  {Surnis}, {Susarla}, {Susobhanan}, {Takahashi}, {Tarafdar}, {Theureau},
  {Tiburzi}, {van der Wateren}, {Vecchio}, {Venkatraman Krishnan}, {Verbiest},
  {Wang}, {Wang}, \& {Wu}}]{EP23.1}
{EPTA Collaboration}, {InPTA Collaboration}, {Antoniadis}, J., {et~al.} 2023,
  \bibinfo{title}{{The second data release from the European Pulsar Timing
  Array. III. Search for gravitational wave signals},} \aap, 678, A50

% type= article
\bibitem[{L. {Ferrarese} \& D. {Merritt}(2000){Ferrarese} \&
  {Merritt}}]{FE00.1}
{Ferrarese}, L., \& {Merritt}, D. 2000, \bibinfo{title}{{A Fundamental Relation
  between Supermassive Black Holes and Their Host Galaxies},} \apjl, 539, L9

% type= article
\bibitem[{H. {Fu} {et~al.}(2018){Fu}, {Steffen}, {Gross}, {Dai}, {Isbell},
  {Lin}, {Wake}, {Xue}, {Bizyaev}, \& {Pan}}]{FU18.1}
{Fu}, H., {Steffen}, J.~L., {Gross}, A.~C., {et~al.} 2018,
  \bibinfo{title}{{SDSS-IV MaNGA: Galaxy Pair Fraction and Correlated Active
  Galactic Nuclei},} \apj, 856, 93

% type= article
\bibitem[{K. {Gebhardt} {et~al.}(2000){Gebhardt}, {Bender}, {Bower},
  {Dressler}, {Faber}, {Filippenko}, {Green}, {Grillmair}, {Ho}, {Kormendy},
  {Lauer}, {Magorrian}, {Pinkney}, {Richstone}, \& {Tremaine}}]{GE00.1}
{Gebhardt}, K., {Bender}, R., {Bower}, G., {et~al.} 2000, \bibinfo{title}{{A
  Relationship between Nuclear Black Hole Mass and Galaxy Velocity
  Dispersion},} \apjl, 539, L13

% type= article
\bibitem[{A. {Georgakakis} {et~al.}(2017){Georgakakis}, {Aird}, {Schulze},
  {Dwelly}, {Salvato}, {Nandra}, {Merloni}, \& {Schneider}}]{GE17.1}
{Georgakakis}, A., {Aird}, J., {Schulze}, A., {et~al.} 2017,
  \bibinfo{title}{{Observational constraints on the specific accretion-rate
  distribution of X-ray-selected AGNs},} \mnras, 471, 1976

% type= article
\bibitem[{J.~E. {Greene} \& L.~C. {Ho}(2006){Greene} \& {Ho}}]{GR06.2}
{Greene}, J.~E., \& {Ho}, L.~C. 2006, \bibinfo{title}{{Measuring Stellar
  Velocity Dispersions in Active Galaxies},} \apj, 641, 117

% type= article
\bibitem[{N. {H{\"a}ring} \& H.-W. {Rix}(2004){H{\"a}ring} \& {Rix}}]{HA04.1}
{H{\"a}ring}, N., \& {Rix}, H.-W. 2004, \bibinfo{title}{{On the Black Hole
  Mass-Bulge Mass Relation},} \apjl, 604, L89

% type= article
\bibitem[{C.~E. {Harris} {et~al.}(2012){Harris}, {Bennert}, {Auger}, {Treu},
  {Woo}, \& {Malkan}}]{HA12.2}
{Harris}, C.~E., {Bennert}, V.~N., {Auger}, M.~W., {et~al.} 2012,
  \bibinfo{title}{{A Local Baseline of the Black Hole Mass Scaling Relations
  for Active Galaxies. II. Measuring Stellar Velocity Dispersion in Active
  Galaxies},} \apjs, 201, 29

% type= article
\bibitem[{T.~M. {Heckman} \& P.~N. {Best}(2014){Heckman} \& {Best}}]{HE14.1}
{Heckman}, T.~M., \& {Best}, P.~N. 2014, \bibinfo{title}{{The Coevolution of
  Galaxies and Supermassive Black Holes: Insights from Surveys of the
  Contemporary Universe},} \araa, 52, 589

% type= article
\bibitem[{T.~M. {Heckman} {et~al.}(2004){Heckman}, {Kauffmann}, {Brinchmann},
  {Charlot}, {Tremonti}, \& {White}}]{HE04.3}
{Heckman}, T.~M., {Kauffmann}, G., {Brinchmann}, J., {et~al.} 2004,
  \bibinfo{title}{{Present-Day Growth of Black Holes and Bulges: The Sloan
  Digital Sky Survey Perspective},} \apj, 613, 109

% type= article
\bibitem[{P.~F. {Hopkins} {et~al.}(2005){Hopkins}, {Hernquist}, {Martini},
  {Cox}, {Robertson}, {Di Matteo}, \& {Springel}}]{HO05.1}
{Hopkins}, P.~F., {Hernquist}, L., {Martini}, P., {et~al.} 2005,
  \bibinfo{title}{{A Physical Model for the Origin of Quasar Lifetimes},}
  \apjl, 625, L71

% type= article
\bibitem[{P.~F. {Hopkins} {et~al.}(2014){Hopkins}, {Kocevski}, \&
  {Bundy}}]{HO14.1}
{Hopkins}, P.~F., {Kocevski}, D.~D., \& {Bundy}, K. 2014, \bibinfo{title}{{Do
  we expect most AGN to live in discs?},} \mnras, 445, 823

% type= article
\bibitem[{M.~C. {Huber} {et~al.}(2026){Huber}, {Comerford}, \&
  {Simon}}]{HU26.2}
{Huber}, M.~C., {Comerford}, J.~M., \& {Simon}, J. 2026,
  \bibinfo{title}{{Overmassive Supermassive Black Holes in SDSS Close Galaxy
  Pairs},} \apj, 1008, 204

% type= article
\bibitem[{M.~C. {Huber} {et~al.}(2025){Huber}, {Simon}, \&
  {Comerford}}]{HU25.1}
{Huber}, M.~C., {Simon}, J., \& {Comerford}, J.~M. 2025, \bibinfo{title}{{The
  Impact of Applying Black Hole{\textendash}Host Galaxy Scaling Relations to
  Large Galaxy Populations},} \apj, 988, 90

% type= article
\bibitem[{D. {Izquierdo-Villalba} {et~al.}(2022){Izquierdo-Villalba}, {Sesana},
  {Bonoli}, \& {Colpi}}]{IZ22.1}
{Izquierdo-Villalba}, D., {Sesana}, A., {Bonoli}, S., \& {Colpi}, M. 2022,
  \bibinfo{title}{{Massive black hole evolution models confronting the n-Hz
  amplitude of the stochastic gravitational wave background},} \mnras, 509,
  3488

% type= article
\bibitem[{D. {Izquierdo-Villalba} {et~al.}(2024){Izquierdo-Villalba}, {Sesana},
  {Colpi}, {Spinoso}, {Bonetti}, {Bonoli}, \& {Valiante}}]{IZ24.1}
{Izquierdo-Villalba}, D., {Sesana}, A., {Colpi}, M., {et~al.} 2024,
  \bibinfo{title}{{Connecting low-redshift LISA massive black hole mergers to
  the nHz stochastic gravitational wave background},} \aap, 686, A183

% type= article
\bibitem[{G. {Kauffmann} \& T.~M. {Heckman}(2009){Kauffmann} \&
  {Heckman}}]{KA09.1}
{Kauffmann}, G., \& {Heckman}, T.~M. 2009, \bibinfo{title}{{Feast and Famine:
  regulation of black hole growth in low-redshift galaxies},} \mnras, 397, 135

% type= article
\bibitem[{G. {Kauffmann} {et~al.}(2003{\natexlab{a}}){Kauffmann}, {Heckman},
  {Tremonti}, {Brinchmann}, {Charlot}, {White}, {Ridgway}, {Brinkmann},
  {Fukugita}, {Hall}, {Ivezi{\'c}}, {Richards}, \& {Schneider}}]{KA03.1}
{Kauffmann}, G., {Heckman}, T.~M., {Tremonti}, C., {et~al.} 2003{\natexlab{a}},
  \bibinfo{title}{{The host galaxies of active galactic nuclei},} \mnras, 346,
  1055

% type= article
\bibitem[{G. {Kauffmann} {et~al.}(2003{\natexlab{b}}){Kauffmann}, {Heckman},
  {White}, {Charlot}, {Tremonti}, {Brinchmann}, {Bruzual}, {Peng}, {Seibert},
  {Bernardi}, {Blanton}, {Brinkmann}, {Castander}, {Cs{\'a}bai}, {Fukugita},
  {Ivezic}, {Munn}, {Nichol}, {Padmanabhan}, {Thakar}, {Weinberg}, \&
  {York}}]{KA03.2}
{Kauffmann}, G., {Heckman}, T.~M., {White}, S.~D.~M., {et~al.}
  2003{\natexlab{b}}, \bibinfo{title}{{Stellar masses and star formation
  histories for $10^{5}$ galaxies from the Sloan Digital Sky Survey},} \mnras,
  341, 33

% type= article
\bibitem[{B.~C. {Kelly}(2007){Kelly}}]{KE07.1}
{Kelly}, B.~C. 2007, \bibinfo{title}{{Some Aspects of Measurement Error in
  Linear Regression of Astronomical Data},} \apj, 665, 1489

% type= article
\bibitem[{N. {Khandai} {et~al.}(2015){Khandai}, {Di Matteo}, {Croft},
  {Wilkins}, {Feng}, {Tucker}, {DeGraf}, \& {Liu}}]{KH15.1}
{Khandai}, N., {Di Matteo}, T., {Croft}, R., {et~al.} 2015,
  \bibinfo{title}{{The MassiveBlack-II simulation: the evolution of haloes and
  galaxies to z {\ensuremath{\sim}} 0},} \mnras, 450, 1349

% type= article
\bibitem[{A. {King} \& C. {Nixon}(2015){King} \& {Nixon}}]{KI15.3}
{King}, A., \& {Nixon}, C. 2015, \bibinfo{title}{{AGN flickering and chaotic
  accretion},} \mnras, 453, L46

% type= article
\bibitem[{C.-H. {Lin} {et~al.}(2023){Lin}, {Chen}, \& {Hwang}}]{LI23.1}
{Lin}, C.-H., {Chen}, K.-J., \& {Hwang}, C.-Y. 2023, \bibinfo{title}{{Rapid
  Growth of Galactic Supermassive Black Holes through Accreting Giant Molecular
  Clouds during Major Mergers of Their Host Galaxies},} \apj, 952, 121

% type= article
\bibitem[{H.-Y. {Liu} {et~al.}(2019){Liu}, {Liu}, {Dong}, {Zhou}, {Wang}, {Lu},
  \& {Yuan}}]{LI19.1}
{Liu}, H.-Y., {Liu}, W.-J., {Dong}, X.-B., {et~al.} 2019, \bibinfo{title}{{A
  Comprehensive and Uniform Sample of Broad-line Active Galactic Nuclei from
  the SDSS DR7},} \apjs, 243, 21

% type= article
\bibitem[{C.~O. {Lousto} \& Y. {Zlochower}(2011){Lousto} \&
  {Zlochower}}]{LO11.2}
{Lousto}, C.~O., \& {Zlochower}, Y. 2011, \bibinfo{title}{{Modeling maximum
  astrophysical gravitational recoil velocities},} \prd, 83, 024003

% type= article
\bibitem[{R. {Maiolino} {et~al.}(2024){Maiolino}, {Scholtz}, {Curtis-Lake},
  {Carniani}, {Baker}, {de Graaff}, {Tacchella}, {{\"U}bler}, {D'Eugenio},
  {Witstok}, {Curti}, {Arribas}, {Bunker}, {Charlot}, {Chevallard},
  {Eisenstein}, {Egami}, {Ji}, {Jones}, {Lyu}, {Rawle}, {Robertson},
  {Rujopakarn}, {Perna}, {Sun}, {Venturi}, {Williams}, \& {Willott}}]{MA24.1}
{Maiolino}, R., {Scholtz}, J., {Curtis-Lake}, E., {et~al.} 2024,
  \bibinfo{title}{{JADES: The diverse population of infant black holes at $4 < z
  < 11$: Merging, tiny, poor, but mighty},} \aap, 691, A145

% type= article
\bibitem[{C. {Marsden} {et~al.}(2020){Marsden}, {Shankar}, {Ginolfi}, \&
  {Zubovas}}]{MA20.1}
{Marsden}, C., {Shankar}, F., {Ginolfi}, M., \& {Zubovas}, K. 2020,
  \bibinfo{title}{{The case for the fundamental M-sigma},} Frontiers in
  Physics, 8, 61

% type= article
\bibitem[{C. {Mazzucchelli} {et~al.}(2023){Mazzucchelli}, {Bischetti},
  {D'Odorico}, {Feruglio}, {Schindler}, {Onoue}, {Ba{\~n}ados}, {Becker},
  {Bian}, {Carniani}, {Decarli}, {Eilers}, {Farina}, {Gallerani}, {Lai},
  {Meyer}, {Rojas-Ruiz}, {Satyavolu}, {Venemans}, {Wang}, {Yang}, \&
  {Zhu}}]{MA23.2}
{Mazzucchelli}, C., {Bischetti}, M., {D'Odorico}, V., {et~al.} 2023,
  \bibinfo{title}{{XQR-30: Black hole masses and accretion rates of 42 $z
  {\ensuremath{\gtrsim}} 6$ quasars},} \aap, 676, A71

% type= article
\bibitem[{J.~T. {Mendel} {et~al.}(2014){Mendel}, {Simard}, {Palmer}, {Ellison},
  \& {Patton}}]{ME14.2}
{Mendel}, J.~T., {Simard}, L., {Palmer}, M., {Ellison}, S.~L., \& {Patton},
  D.~R. 2014, \bibinfo{title}{{A Catalog of Bulge, Disk, and Total Stellar Mass
  Estimates for the Sloan Digital Sky Survey},} \apjs, 210, 3

% type= article
\bibitem[{H. {Middleton} {et~al.}(2021){Middleton}, {Sesana}, {Chen},
  {Vecchio}, {Del Pozzo}, \& {Rosado}}]{MI21.1}
{Middleton}, H., {Sesana}, A., {Chen}, S., {et~al.} 2021,
  \bibinfo{title}{{Massive black hole binary systems and the NANOGrav 12.5 yr
  results},} \mnras, 502, L99

% type= article
\bibitem[{J. {Molina} {et~al.}(2024){Molina}, {Ho}, \& {Knudsen}}]{MO24.1}
{Molina}, J., {Ho}, L.~C., \& {Knudsen}, K.~K. 2024, \bibinfo{title}{{The
  $M_\bullet$-$\sigma_e$ relation for local type 1 AGNs and quasars},} arXiv
  e-prints, arXiv:2409.08893

% type= article
\bibitem[{J.~A. {O'Leary} {et~al.}(2021){O'Leary}, {Moster}, \&
  {Kr{\"a}mer}}]{OL21.1}
{O'Leary}, J.~A., {Moster}, B.~P., \& {Kr{\"a}mer}, E. 2021,
  \bibinfo{title}{{EMERGE: constraining merging probabilities and time-scales
  of close galaxy pairs},} \mnras, 503, 5646

% type= article
\bibitem[{F. {Pacucci} {et~al.}(2023){Pacucci}, {Nguyen}, {Carniani},
  {Maiolino}, \& {Fan}}]{PA23.1}
{Pacucci}, F., {Nguyen}, B., {Carniani}, S., {Maiolino}, R., \& {Fan}, X. 2023,
  \bibinfo{title}{{JWST CEERS and JADES Active Galaxies at $z = 4-7$ Violate the
  Local M $_{{\textbullet}}$-M $_{{\ensuremath{\star}}}$ Relation at
  $>3{\ensuremath{\sigma}}$: Implications for Low-mass Black Holes and Seeding
  Models},} \apjl, 957, L3

% type= article
\bibitem[{C.~Y. {Peng}(2007){Peng}}]{PE07.1}
{Peng}, C.~Y. 2007, \bibinfo{title}{{How Mergers May Affect the Mass Scaling
  Relation between Gravitationally Bound Systems},} \apj, 671, 1098

% type= article
\bibitem[{A. {Peres}(1962){Peres}}]{PE62.1}
{Peres}, A. 1962 Physical Review, 128, 2471

% type= article
\bibitem[{G. {Pratten} {et~al.}(2023){Pratten}, {Schmidt}, {Middleton}, \&
  {Vecchio}}]{PR23.1}
{Pratten}, G., {Schmidt}, P., {Middleton}, H., \& {Vecchio}, A. 2023,
  \bibinfo{title}{{Precision tracking of massive black hole spin evolution with
  LISA},} \prd, 108, 124045

% type= article
\bibitem[{J. {Prieto} {et~al.}(2021){Prieto}, {Escala}, {Privon}, \&
  {d'Etigny}}]{PR21.1}
{Prieto}, J., {Escala}, A., {Privon}, G.~C., \& {d'Etigny}, J. 2021,
  \bibinfo{title}{{Black hole fuelling in galaxy mergers: a high-resolution
  analysis},} \mnras, 508, 3672

% type= article
\bibitem[{D.~J. {Reardon} {et~al.}(2023){Reardon}, {Zic}, {Shannon}, {Hobbs},
  {Bailes}, {Di Marco}, {Kapur}, {Rogers}, {Thrane}, {Askew}, {Bhat},
  {Cameron}, {Cury{\l}o}, {Coles}, {Dai}, {Goncharov}, {Kerr}, {Kulkarni},
  {Levin}, {Lower}, {Manchester}, {Mandow}, {Miles}, {Nathan}, {Os{\l}owski},
  {Russell}, {Spiewak}, {Zhang}, \& {Zhu}}]{RE23.1}
{Reardon}, D.~J., {Zic}, A., {Shannon}, R.~M., {et~al.} 2023,
  \bibinfo{title}{{Search for an Isotropic Gravitational-wave Background with
  the Parkes Pulsar Timing Array},} \apjl, 951, L6

% type= article
\bibitem[{A. {Ricarte} {et~al.}(2021){Ricarte}, {Tremmel}, {Natarajan}, \&
  {Quinn}}]{RI21.2}
{Ricarte}, A., {Tremmel}, M., {Natarajan}, P., \& {Quinn}, T. 2021,
  \bibinfo{title}{{Unveiling the Population of Wandering Black Holes via
  Electromagnetic Signatures},} \apjl, 916, L18

% type= article
\bibitem[{J.~C. {Runnoe} {et~al.}(2012){Runnoe}, {Brotherton}, \&
  {Shang}}]{RU12.2}
{Runnoe}, J.~C., {Brotherton}, M.~S., \& {Shang}, Z. 2012,
  \bibinfo{title}{{Erratum: Updating quasar bolometric luminosity
  corrections},} \mnras, 427, 1800

% type= article
\bibitem[{A. {Saintonge} \& B. {Catinella}(2022){Saintonge} \&
  {Catinella}}]{SA22.3}
{Saintonge}, A., \& {Catinella}, B. 2022, \bibinfo{title}{{The Cold
  Interstellar Medium of Galaxies in the Local Universe},} \araa, 60, 319

% type= article
\bibitem[{M. {Sayeb} {et~al.}(2021){Sayeb}, {Blecha}, {Kelley}, {Gerosa},
  {Kesden}, \& {Thomas}}]{SA21.1}
{Sayeb}, M., {Blecha}, L., {Kelley}, L.~Z., {et~al.} 2021,
  \bibinfo{title}{{Massive black hole binary inspiral and spin evolution in a
  cosmological framework},} \mnras, 501, 2531

% type= article
\bibitem[{K. {Schawinski} {et~al.}(2015){Schawinski}, {Koss}, {Berney}, \&
  {Sartori}}]{SC15.1}
{Schawinski}, K., {Koss}, M., {Berney}, S., \& {Sartori}, L.~F. 2015,
  \bibinfo{title}{{Active galactic nuclei flicker: an observational estimate of
  the duration of black hole growth phases of 10$^{5}$ yr},} \mnras, 451, 2517

% type= article
\bibitem[{A.~L. {Schechter} {et~al.}(2025){Schechter}, {Genel}, {Terrazas},
  {Comerford}, {Hartley}, {Somerville}, {Nevin}, {Simon}, \& {Nelson}}]{SC25.1}
{Schechter}, A.~L., {Genel}, S., {Terrazas}, B., {et~al.} 2025,
  \bibinfo{title}{{Enhanced Star Formation and Black Hole Accretion Rates in
  Galaxy Mergers in IllustrisTNG50},} \apj, 989, 149

% type= article
\bibitem[{J.~D. {Schnittman} \& A. {Buonanno}(2007){Schnittman} \&
  {Buonanno}}]{SC07.1}
{Schnittman}, J.~D., \& {Buonanno}, A. 2007, \bibinfo{title}{{The Distribution
  of Recoil Velocities from Merging Black Holes},} \apjl, 662, L63

% type= article
\bibitem[{A. {Sesana}(2013){Sesana}}]{SE13.1}
{Sesana}, A. 2013, \bibinfo{title}{{Systematic investigation of the expected
  gravitational wave signal from supermassive black hole binaries in the pulsar
  timing band},} \mnras, 433, L1

% type= article
\bibitem[{F. {Shankar} {et~al.}(2025){Shankar}, {Bernardi}, {Roberts},
  {Arana-Catania}, {Grubenmann}, {Habouzit}, {Smith}, {Marsden}, {Varadarajan},
  {Tetilla}, {Angl{\'e}s-Alc{\'a}zar}, {Boco}, {Farrah}, {Fu}, {Haniewicz},
  {Lapi}, {Lovell}, {Menci}, {Powell}, \& {Ricci}}]{SH25.1}
{Shankar}, F., {Bernardi}, M., {Roberts}, D., {et~al.} 2025,
  \bibinfo{title}{{Probing the co-evolution of SMBHs and their hosts from
  scaling relations pairwise residuals: dominance of stellar velocity
  dispersion and host halo mass},} \mnras

% type= article
\bibitem[{Y. {Shen} {et~al.}(2024){Shen}, {Grier}, {Horne}, {Stone}, {Li},
  {Yang}, {Homayouni}, {Trump}, {Anderson}, {Brandt}, {Hall}, {Ho}, {Jiang},
  {Petitjean}, {Schneider}, {Tao}, {Donnan}, {AlSayyad}, {Bershady}, {Blanton},
  {Bizyaev}, {Bundy}, {Chen}, {Davis}, {Dawson}, {Fan}, {Greene},
  {Gr{\"o}ller}, {Guo}, {Ibarra-Medel}, {Jiang}, {Keenan}, {Kollmeier},
  {Lejoly}, {Li}, {de la Macorra}, {Moe}, {Nie}, {Rossi}, {Smith}, {Tee},
  {Weijmans}, {Xu}, {Yue}, {Zhou}, {Zhou}, \& {Zou}}]{SH24.1}
{Shen}, Y., {Grier}, C.~J., {Horne}, K., {et~al.} 2024, \bibinfo{title}{{The
  Sloan Digital Sky Survey Reverberation Mapping Project: Key Results},} \apjs,
  272, 26

% type= article
\bibitem[{A. {Silva} {et~al.}(2021){Silva}, {Marchesini}, {Silverman},
  {Martis}, {Iono}, {Espada}, \& {Skelton}}]{SI21.1}
{Silva}, A., {Marchesini}, D., {Silverman}, J.~D., {et~al.} 2021,
  \bibinfo{title}{{Galaxy Mergers up to $z < 2.5$. II. AGN Incidence in Merging
  Galaxies at Separations of 3-15 kpc},} \apj, 909, 124

% type= article
\bibitem[{R.~S. {Somerville} \& R. {Dav{\'e}}(2015){Somerville} \&
  {Dav{\'e}}}]{SO15.1}
{Somerville}, R.~S., \& {Dav{\'e}}, R. 2015, \bibinfo{title}{{Physical Models
  of Galaxy Formation in a Cosmological Framework},} \araa, 53, 51

% type= article
\bibitem[{J.~L. {Steffen} {et~al.}(2023){Steffen}, {Fu}, {Brownstein},
  {Comerford}, {Cruz-Gonz{\'a}lez}, {Sophia Dai}, {Drory}, {Gross}, {Alenka
  Negrete}, \& {Yan}}]{ST23.1}
{Steffen}, J.~L., {Fu}, H., {Brownstein}, J.~R., {et~al.} 2023,
  \bibinfo{title}{{SDSS-IV MaNGA: How Galaxy Interactions Influence Active
  Galactic Nuclei},} \apj, 942, 107

% type= article
\bibitem[{A. {Stemo} {et~al.}(2021){Stemo}, {Comerford}, {Barrows}, {Stern},
  {Assef}, {Griffith}, \& {Schechter}}]{ST21.1}
{Stemo}, A., {Comerford}, J.~M., {Barrows}, R.~S., {et~al.} 2021,
  \bibinfo{title}{{A Catalog of 204 Offset and Dual Active Galactic Nuclei
  (AGNs): Increased AGN Activation in Major Mergers and Separations under 4
  kpc},} \apj, 923, 36

% type= article
\bibitem[{M.~R. {Sturm} \& A.~E. {Reines}(2024){Sturm} \& {Reines}}]{ST24.1}
{Sturm}, M.~R., \& {Reines}, A.~E. 2024, \bibinfo{title}{{A Breakdown of the
  Black Hole{\textendash}Bulge Mass Relation in Local Active Galaxies},} \apj,
  971, 173

% type= article
\bibitem[{L.~J. {Tacconi} {et~al.}(2013){Tacconi}, {Neri}, {Genzel}, {Combes},
  {Bolatto}, {Cooper}, {Wuyts}, {Bournaud}, {Burkert}, {Comerford}, {Cox},
  {Davis}, {F{\"o}rster Schreiber}, {Garc{\'\i}a-Burillo}, {Gracia-Carpio},
  {Lutz}, {Naab}, {Newman}, {Omont}, {Saintonge}, {Shapiro Griffin}, {Shapley},
  {Sternberg}, \& {Weiner}}]{TA13.1}
{Tacconi}, L.~J., {Neri}, R., {Genzel}, R., {et~al.} 2013,
  \bibinfo{title}{{Phibss: Molecular Gas Content and Scaling Relations in $z
  \sim 1-3$ Massive, Main-sequence Star-forming
  Galaxies},} \apj, 768, 74

% type= article
\bibitem[{B.~A. {Terrazas} {et~al.}(2020){Terrazas}, {Bell}, {Pillepich},
  {Nelson}, {Somerville}, {Genel}, {Weinberger}, {Habouzit}, {Li}, {Hernquist},
  \& {Vogelsberger}}]{TE20.1}
{Terrazas}, B.~A., {Bell}, E.~F., {Pillepich}, A., {et~al.} 2020,
  \bibinfo{title}{{The relationship between black hole mass and galaxy
  properties: examining the black hole feedback model in IllustrisTNG},}
  \mnras, 493, 1888

% type= inbook
\bibitem[{K.~S. {Thorne}(1987){Thorne}}]{TH87.1}
{Thorne}, K.~S. 1987, {Gravitational radiation.}, ed. S.~W. {Hawking} \&
  W.~{Israel}, 330--458

% type= article
\bibitem[{E. {Treister} {et~al.}(2012){Treister}, {Schawinski}, {Urry}, \&
  {Simmons}}]{TR12.1}
{Treister}, E., {Schawinski}, K., {Urry}, C.~M., \& {Simmons}, B.~D. 2012,
  \bibinfo{title}{{Major Galaxy Mergers Only Trigger the Most Luminous Active
  Galactic Nuclei},} \apjl, 758, L39
  
% type= article
\bibitem[{M. {Tremmel} {et~al.}(2017){Tremmel}, {Karcher}, {Governato},
  {Volonteri}, {Quinn}, {Pontzen}, {Anderson}, \& {Bellovary}}]{TR17.1}
{Tremmel}, M., {Karcher}, M., {Governato}, F., {et~al.} 2017,
  \bibinfo{title}{{The Romulus cosmological simulations: a physical approach to
  the formation, dynamics and accretion models of SMBHs},} \mnras, 470, 1121

% type= article
\bibitem[{A. {Trinca} {et~al.}(2024){Trinca}, {Valiante}, {Schneider},
  {Juod{\v{z}}balis}, {Maiolino}, {Graziani}, {Lupi}, {Natarajan}, {Volonteri},
  \& {Zana}}]{TR24.1}
{Trinca}, A., {Valiante}, R., {Schneider}, R., {et~al.} 2024,
  \bibinfo{title}{{Episodic super-Eddington accretion as a clue to Overmassive
  Black Holes in the early Universe},} arXiv e-prints, arXiv:2412.14248

% type= article
\bibitem[{S. {Van Wassenhove} {et~al.}(2012){Van Wassenhove}, {Volonteri},
  {Mayer}, {Dotti}, {Bellovary}, \& {Callegari}}]{VA12.1}
{Van Wassenhove}, S., {Volonteri}, M., {Mayer}, L., {et~al.} 2012,
  \bibinfo{title}{{Observability of Dual Active Galactic Nuclei in Merging
  Galaxies},} \apjl, 748, L7

% type= article
\bibitem[{M. {Villar-Mart{\'{\i}}n} {et~al.}(2011){Villar-Mart{\'{\i}}n},
  {Tadhunter}, {Humphrey}, {Encina}, {Delgado}, {Torres}, \&
  {Mart{\'{\i}}nez-Sansigre}}]{VI11.1}
{Villar-Mart{\'{\i}}n}, M., {Tadhunter}, C., {Humphrey}, A., {et~al.} 2011,
  \bibinfo{title}{{Interactions, star formation and extended nebulae in SDSS
  type 2 quasars at z \~{} 0.3-0.6},} \mnras, 416, 262

% type= article
\bibitem[{M. {Volonteri}(2007){Volonteri}}]{VO07.2}
{Volonteri}, M. 2007, \bibinfo{title}{{Gravitational Recoil: Signatures on the
  Massive Black Hole Population},} \apjl, 663, L5

% type= article
\bibitem[{M. {Volonteri} \& P. {Madau}(2008){Volonteri} \& {Madau}}]{VO08.1}
{Volonteri}, M., \& {Madau}, P. 2008, \bibinfo{title}{{Off-nuclear AGN as a
  signature of recoiling massive black holes},} \apj, 687, 57

% type= article
\bibitem[{M. {Volonteri} {et~al.}(2005){Volonteri}, {Madau}, {Quataert}, \&
  {Rees}}]{VO05.3}
{Volonteri}, M., {Madau}, P., {Quataert}, E., \& {Rees}, M.~J. 2005,
  \bibinfo{title}{{The Distribution and Cosmic Evolution of Massive Black Hole
  Spins},} \apj, 620, 69

% type= article
\bibitem[{S. {Wang} {et~al.}(2026){Wang}, {Woo}, {Villafa{\~n}a}, {Treu}, \&
  {Gallo}}]{WA26.1}
{Wang}, S., {Woo}, J.-H., {Villafa{\~n}a}, L., {Treu}, T., \& {Gallo}, E. 2026,
  \bibinfo{title}{{Dynamical Modeling of the Broad-line Region with High-mass
  Active Galactic Nuclei and Constraints on the Virial Factor},} \apj, 1000,
  180

% type= article
\bibitem[{J.-H. {Woo} {et~al.}(2026){Woo}, {Kim}, {Cho}, \& {Wang}}]{WO26.1}
{Woo}, J.-H., {Kim}, J., {Cho}, H., \& {Wang}, S. 2026, \bibinfo{title}{{New
  Black Hole Mass Calibrations and the Fundamental Plane of the Broad-line
  Region Size, Luminosity, and Velocity},} \apj, 1003, 123

% type= article
\bibitem[{H. {Xu} {et~al.}(2023){Xu}, {Chen}, {Guo}, {Jiang}, {Wang}, {Xu},
  {Xue}, {Caballero}, {Yuan}, {Xu}, {Wang}, {Hao}, {Luo}, {Lee}, {Han},
  {Jiang}, {Shen}, {Wang}, {Wang}, {Xu}, {Wu}, {Manchester}, {Qian}, {Guan},
  {Huang}, {Sun}, \& {Zhu}}]{XU23.1}
{Xu}, H., {Chen}, S., {Guo}, Y., {et~al.} 2023, \bibinfo{title}{{Searching for
  the Nano-Hertz Stochastic Gravitational Wave Background with the Chinese
  Pulsar Timing Array Data Release I},} Research in Astronomy and Astrophysics,
  23, 075024

% type= article
\bibitem[{C. {Yang} {et~al.}(2019){Yang}, {Ge}, \& {Lu}}]{YA19.1}
{Yang}, C., {Ge}, J.-Q., \& {Lu}, Y.-J. 2019, \bibinfo{title}{{Hydrodynamical
  simulations of the triggering of nuclear activities by minor mergers of
  galaxies},} Research in Astronomy and Astrophysics, 19, 177

% type= article
\bibitem[{Q. {Yu} \& S. {Tremaine}(2002){Yu} \& {Tremaine}}]{YU02.1}
{Yu}, Q., \& {Tremaine}, S. 2002, \bibinfo{title}{{Observational constraints on
  growth of massive black holes},} \mnras, 335, 965

% type= article
\bibitem[{X.-J. {Zhu} {et~al.}(2019){Zhu}, {Cui}, \& {Thrane}}]{ZH19.1}
{Zhu}, X.-J., {Cui}, W., \& {Thrane}, E. 2019, \bibinfo{title}{{The minimum and
  maximum gravitational-wave background from supermassive binary black holes},}
  \mnras, 482, 2588

\end{thebibliography}

\end{document}